\documentclass{aa}

\usepackage{amsmath}
\usepackage{txfonts}
\usepackage{orcidlink}

\usepackage{siunitx}
\usepackage[version=4]{mhchem}
\DeclareSIUnit\angstrom{\text{\AA}}

\usepackage{graphicx}
\usepackage{float}
\usepackage{placeins}
\usepackage{lscape}
\usepackage{subfigure}

\usepackage[table]{xcolor}
\usepackage{booktabs}
\usepackage{tabularx}
\usepackage{array}
\usepackage{multirow}

\usepackage{natbib}

\usepackage{hyperref}
\hypersetup{
    colorlinks=true,
    urlcolor=blue,
    citecolor=blue,
    linkcolor=blue
}

\begin{document}

\title{MIDIS: Probing Little Red Dots at the Highest Redshifts}

\subtitle{Selecting and Modelling the Continuum}

\author{Gaurav Senthil Kumar\,\orcidlink{0000-0003-4454-351X}\inst{1}\corrauth{gaurav.senthil.2001@gmail.com}
\and Jens Melinder\,\orcidlink{0000-0003-0470-8754}\inst{1}
\and Soumil Maulick\,\orcidlink{0009-0003-8568-4850}\inst{1}
\and Göran Östlin\,\orcidlink{0000-0002-3005-1349}\inst{1}
\and Monish A. Poojar\,\orcidlink{0009-0004-6075-8793}\inst{2}
\and Pierluigi Rinaldi\,\orcidlink{0000-0002-5104-8245}\inst{3,4}
\and Pablo G. Pérez-González\,\orcidlink{0000-0003-4528-5639}\inst{5}
\and Victoria Bollo\,\orcidlink{0000-0002-9842-296X}\inst{1}
\and Mahmoud Hamed\,\orcidlink{0000-0001-9626-9642}\inst{5}
\and Kaj Grimstrup\,\orcidlink{0009-0002-7616-2287}\inst{6}
\and Laura Belling Fuglsang\,\orcidlink{0009-0009-2428-4873}\inst{7,8}
\and Luis Colina\,\orcidlink{0000-0002-9090-4227}\inst{5}
\and Almudena Alonso-Herrero\,\orcidlink{0000-0001-6794-2519}\inst{9}
\and Santosh Harish\,\orcidlink{0000-0003-0129-2079}\inst{10}
\and J. \'Alvarez-M\'arquez\,\orcidlink{0000-0002-7093-1877}\inst{5}
\and Aayush Arya\,\orcidlink{0000-0001-6782-407X}\inst{8,11}
\and Arjan Bik\,\orcidlink{0000-0001-8068-0891}\inst{1}
\and Karina I. Caputi\,\orcidlink{0000-0001-8183-1460}\inst{12}
\and Alejandro Crespo Gómez\,\orcidlink{0000-0003-2119-277X}\inst{10}
\and Anjasha Gangopadhyay\,\orcidlink{0000-0002-3884-5637}\inst{1,13}
\and Avinash Singh\,\orcidlink{0000-0003-2091-622X}\inst{1}
\and Paul P.~van der Werf\,\orcidlink{0000-0001-5434-5942}\inst{14}
\and Fabian Walter\,\orcidlink{0000-0003-4793-7880}\inst{15}
}
\institute{%
    Department of Astronomy, Oskar Klein Centre, Stockholm University,
    AlbaNova University Center, 106 91 Stockholm, Sweden 
\and Department of Physics, IISER Bhopal, Bhauri Bypass Road,
    Bhopal 462066, India 
\and Department of Astronomy, The University of Texas at Austin,
    Austin, TX 78712, USA 
\and Cosmic Frontier Center, The University of Texas at Austin,
    Austin, TX 78712, USA 
\and Centro de Astrobiología (CAB), CSIC--INTA,
    Ctra. de Torrejón a Ajalvir, km 4,
    28850 Torrejón de Ardoz, Madrid, Spain 
\and Department of Physics and Astronomy, University of Victoria,
    3800 Finnerty Road, Victoria, BC V8P~5C2, Canada 
\and Université Lyon 1, ENS de Lyon, CNRS, CRAL, UMR 5574,
    9 avenue Charles André, 69230 Saint-Genis-Laval, France 
\and Cosmic Dawn Center (DAWN), Denmark 
\and Centro de Astrobiología (CAB), CSIC--INTA,
    Camino Bajo del Castillo s/n,
    28692 Villanueva de la Cañada, Madrid, Spain 
\and Space Telescope Science Institute, 3700 San Martin Drive,
    Baltimore, MD 21218, USA 
\and Niels Bohr Institute, University of Copenhagen,
    Jagtvej 155, 2200 Copenhagen N, Denmark 
\and Kapteyn Astronomical Institute, University of Groningen,
    P.O. Box 800, 9700~AV Groningen, The Netherlands 
\and Indian Institute of Astrophysics, II Block, Koramangala,
    Bengaluru 560034, Karnataka, India 
\and Leiden Observatory, Leiden University,
    P.O. Box 9513, 2300~RA Leiden, The Netherlands 
\and Max-Planck-Institut für Astronomie, Königstuhl 17,
    D-69117 Heidelberg, Germany 
}
\date{Received xxxx/xx/xx}

  \abstract
  {JWST has revealed a population of compact, V-shaped spectral continuum sources in the early universe with features common to both active galactic nuclei (AGN) and non-AGN sources, known as Little Red Dots (LRDs). The nature of these sources remains inconclusive. Beyond $z=7$, the observed number density of LRDs declines sharply; whether this reflects an intrinsic decline or limitations in NIRCam-based colour selection remains unclear.}
  {This work aims to develop NIRCam--MIRI colour-compactness selection criteria for LRDs at $z>6$ and test three continuum models against the available photometry.} 
  {Three redshift-optimised colour-compactness cuts were designed to select LRDs from NIRCam JADES and MIRI MIDIS/MIDIS-Red over an area of \SI{7.6}{arcmin^2}. The selected LRDs were fitted using models developed in \texttt{PROSPECTOR} to statistically distinguish Star-Forming (SF), Dust Obscured AGN (DOA), and Gas Obscured AGN (GOA) models.}
  {The selection criteria yield six LRDs across $6.3\leq z\leq 8.5$. Redshift tracks of the adopted LRD templates satisfy the color cuts out to $z=12$. Model comparison disfavours the SF model ($\Delta \mathrm{BIC}>9$) for all sources relative to the best-fitting AGN model. For four of the six sources, GOA is favoured over DOA, while the two models are degenerate for the other two sources. The UV luminosity function is flat across $-19 \leq M_{\mathrm{UV}} \leq -17$ and is consistent with the UV-integrated number density. The optically integrated number density shows little or no evolution between $6<z<10$ compared to NIRCam-only studies, reflecting MIRI's ability to recover LRDs. The GOA black hole masses estimated for all objects are 1--2 dex lower than both DOA estimates and literature values obtained from single-epoch virial mass estimators. For all six sources, the GOA black hole masses are consistent with electron-scattering-corrected mass estimates at $10^{5\text{--}7} M_\odot$.
  The inferred cocoon radii are comparable to the characteristic sizes of local AGN BLRs.}
  {}

\maketitle

\section{Introduction}

The earliest data from the JWST Near Infrared Camera (NIRCam; \citealt{2023PASP..135b8001R}) observations of the high-redshift universe have revealed a unique population of objects known as Little Red Dots (LRDs) \citep{mathee_first_lrd, 2023ApJ...954L...4K, P_rez_Gonz_lez_2023,2023Natur.616..266L}. They have the peculiar property of being optically red and compact, with flat rest-frame UV slopes. Furthermore, their SED is characterized by a V-shaped continuum in $F_\lambda$ vs $\lambda$ with the inflection point often occurring at the Balmer limit \citep{Setton_2025, meghana}. The population of these sources, selected with a V-shaped SED, shows strong evidence of broad Balmer lines on the order of \SI{1000}{km\,s^{-1}}, suggesting the presence of Doppler-broadened lines originating from an active galactic nucleus (AGN) \citep{Hviding_2025, Juod2024MNRAS,wang2025,2024ApJ...964...39G}. Previous studies \citep[e.g.][]{Labbe_2025, Furtak_2024,mathee_first_lrd,2024ApJ...964...39G}, assuming type 1 AGN, estimate the black hole masses ($M_\mathrm{BH}$) of $\geq 10^6 M_\odot$, using a single-epoch virial mass estimator \citep{shen2013massquasars, Vestergaard_2006, Laor_1998, 2005ApJ...630..122G}. The latest studies, enabled by multi-epoch observations of gravitationally lensed LRDs \citep{f, 2025MNRAS.544.3900J}, show that LRDs have small but statistically significant variability in \ce{H\alpha} equivalent width. 

Previous photometric searches for LRDs have primarily combined compactness criteria with JWST/NIRCam colors or continuum slopes which trace their characteristic red rest-frame optical emission and typically blue rest-frame UV emission \citep{2024ApJ...963..128B,
2024ApJ...964...39G,
2024ApJ...968...38K,
Labbe_2025,
2025ApJ...986..126K,
Akins2025}. Spectroscopic studies show the purity and completeness of photometric selections depend on the adopted criteria. \citet{Hviding_2025} found that a sample with $\mathrm{F444W}<26.5$ recovers $50$--$80\%$ of the spectroscopically confirmed LRDs. However, combining the methods used in \citet{barro2026comprehensive}, \citet{2024ApJ...968...38K}, and \citet{2025ApJ...986..126K} to create a broad color selection can recover $>95\%$ of known spectroscopically confirmed LRDs. This highlights the importance of accounting for selection biases when characterizing the demographic diversity of LRDs \citep{2026arXiv260407138R}.

LRD abundance studies have shown that the number density peaks at $z\approx 5$--$7$ and that they are more abundant than X-ray-selected AGNs at the same UV absolute magnitude ($M_\mathrm{UV}$) by \SI{1}{dex} \citep{Parsa2017,2019MNRAS.488.1035K,2025ApJ...986..126K}. A plausible reason for the reduced abundance is the insufficient sensitivity of X-ray surveys to detect the X-ray emission of most AGN at $z>7$. The discrepancy decreases to \SI{0.6}{dex} at lower redshifts of $z\approx5$ \citep{2025ApJ...986..126K}, suggesting a potentially unexplored evolutionary pathway for AGNs. To understand the evolution of LRDs and their connection to the observed AGN population, the number density of LRDs needs to be constrained across various redshifts. Most studies to date have identified LRDs concentrated at $z<8$. Selecting LRDs at $z\geq8$ becomes increasingly difficult as strong emission lines increasingly contaminate rising rest-frame optical colors, and the baselines for measuring the optical slope become shorter. In particular, \citet{2025ApJ...995...21T} point out that at $z\approx10$, it becomes difficult to distinguish a Balmer-break galaxy from an LRD using only NIRCam filters.

Unlike typical AGNs, neither individual sources nor stacked LRDs are generally detected in radio \citep{Akins2025, Perger2025, Mazzolari_2026} or X-ray observations \citep{Akins2025, Yue2024, Ananna2024, 2026ApJ...997..364L}. Although \ce{H\alpha} is variable, significant broad-band variability is not found in the majority of LRDs \citep{2025ApJ...983L..26T,2025ApJ...985..119Z,f, Kokubo_2025}. The strongest constraint on compact morphology in the rest-frame optical comes from gravitationally lensed LRDs, which limit the effective radius to $\leq \SI{30}{pc}$ \citep{Furtak_2024}. Unlike rest-frame optical emission, the rest-frame UV emission tends to be extended \citep[see e.g.][]{Rinaldi_2025}. The non-detection in radio and X-rays, as well as the lack of continuum variability over the time scales and depths currently sampled in broad-band photometry, has been argued to allow for a potential AGN-free scenario for these objects \citep{2025ApJ...985..119Z,2025ApJ...983L..26T, Kokubo_2025, Perger2025}.

A proposed AGN-free scenario pictures LRDs as massive, compact galaxies where emission lines are broadened by deep gravitational potentials formed by dense stellar populations. These galaxies have been inferred to have stellar masses $M_\star\approx 10^{9}$--$10^{11}M_\odot$ in radii of $\SI{100}{pc}$. These systems can naturally emit nebular lines with velocity dispersions of $\approx \SI{1500}{kms^{-1}}$\citep{Baggen_2024_,roy2026littlereddotsfire, Pérez-González_2024}. 

An early interpretation of LRDs invoked a conventional explanation: a dust-reddened AGN produces rising rest-frame optical emission due to extinction, while a relatively dust-free host galaxy provides a blue UV continuum \citep{Labbe_2025,2025ApJ...986..126K}. This explanation is further supported by dusty-AGN SED models for LRDs \citep{2025ApJ...980...36L} and by MIRI evidence for rising NIR continuum from AGN-heated dust \citep{2025A&A...704A.313D}. The dust torus in \citet{2024arXiv241204557L} was too bright and incompatible with MIRI observations, as shown in \citet{Pérez-González_2024}. Recent modeling suggests that LRDs are super-Eddington AGN observed through an anisotropic distribution of dusty clouds concentrated in the equatorial plane \citep{2026A&A...715A..15M,2026A&A...714A.276M}. To reproduce the luminosity function, the model requires a modest dust covering factor that decreases with increasing luminosity \citep{2026A&A...715A..15M}. A larger covering factor would increase the probability that a line of sight intersects multiple clouds, leading to stronger reddening of the optical continuum. It would also increase the fraction of the intrinsic emission reprocessed by dust.

An exotic interpretation is that super-Eddington accretion and radiative reprocessing in a dense gaseous cocoon could explain the lack of AGN features. Indeed, \citet{inayoshi2025weaknessxraysvariabilityhighredshift} show that black holes with $M_\mathrm{BH}\leq 10^{7\text{--}9} M_\odot$ that contain super-Eddington-accreting discs have radiation-driven outflows to transport mass from the disc to the poles. This produces a high-density, moderately optically thick warm corona. This corona inverse-Compton scatters accretion-disc photons and softens the X-ray spectrum, while photon trapping suppresses short-timescale UV and optical variability \citep{inayoshi2025weaknessxraysvariabilityhighredshift}. If the gas is optically thick enough, the X-ray photons can be quenched to the point of suppression \citep{sneppen2026quenchingxrayemissionlittle}. The discovery of electron-scattering wings in Balmer emission lines in high Signal-to-Noise ratio (SNR) and high-resolution LRD spectra suggests electron scattering through large columns of ionized gas surrounding the central black holes \citep{2026Natur.649..574R,degraaff2026littlereddotshost}. Black hole mass estimates based on both the electron-scattering model \citep{2026Natur.649..574R} and bolometric luminosities \citep{2026ApJ...999..183U, Greene_2026_k,2026arXiv260220247P} point to $M_\mathrm{BH}\sim10^{5-7}M_\odot$. This model naturally accounts for Balmer breaks and \ce{He I} and Balmer absorption \citep{Sneppen_cacooon_sirrroco,2025ApJ...980L..27I}, deviation from Case B recombination ratios \citep{caseB}, and radio and X-ray suppression. A related, although physically distinct, interpretation invokes dense thermalising gas with a stellar atmosphere-like structure surrounding the accreting black hole, and is known as the $\mathrm{BH}^{*}$ model \citep{Naidu2026}.

Combining NIRCam and MIRI photometry helps resolve degeneracies between models by tracing the rising rest-frame optical continuum over the same wavelength range as NIRCam-only selection of lower-redshift LRDs, while also reducing contamination. \citet{2025ApJ...995...21T} used a MIRI F770W band together with NIRCam F444W to select the highest-redshift LRD condidate with confirmed $z_{\rm spec}=10.31$ \citep{tanaka_2026_ember}. Other MIRI studies investigated MIR emission of lower-redshift LRDs using MIRI with NIRCam-only selected LRDs. \citet{Pérez-González_2024} used lower-redshift LRDs with MIRI footprints to test whether their compact emission was consistent with a stellar continuum near the rest-frame \SI{1.6}{\micro m} bump, using $\mathrm{F770W}-\mathrm{F1000W}$ and $\mathrm{F770W}-\mathrm{F1280W}$ colors. \citet{barro2026comprehensive} used rest-frame $1$--$\SI{3}{\micro m}$ colors to constrain hot dust emission, and \citet{Leung_2025} fitted the full NIRCam--MIRI SEDs to assess the relative contributions of stars and AGN. However, all three studies \citep{barro2026comprehensive, Leung_2025, Pérez-González_2024} used NIRCam-only selected LRDs rather than using MIRI as a complementary filter to find new sources.

This work has two primary goals. The first is to propose new MIRI--NIRCam photometric selection criteria for $z>6$ LRDs while maximizing completeness and minimizing contamination. The second goal is to investigate the physical source of the continuum emission by fitting the broad-band photometry with different SED models. These models are a Gas obscured AGN (GOA), a Dust obscured AGN (DOA), and finally a pure Star-forming galaxy (SF). 

To reach faint, high-redshift LRDs, possibly with a weaker rest-frame optical rise, this study uses the deepest MIRI observations to date from the MIRI Deep Imaging Survey (MIDIS; \citealt{MIDIS_}) and MIDIS-Red (Östlin et al., in prep.). This data set contains observations in the F560W, F770W, and F1000W filters of the Hubble Ultra Deep Field (HUDF; \citealt{2006AJ....132.1729B}).

The paper is organized as follows: Sect.~\ref{Photometry} presents the HST, MIRI, and NIRCam data used to select the LRDs in the observed field. Sect.~\ref{sec:selection} describes the selection criteria and the underlying philosophy, followed by the selection results. Sect.~\ref{sec:models} presents the model descriptions for the stellar and AGN component models used to describe the LRDs. The statistical results of the modeling are presented in Sect.~\ref{sec:modelling results}. The UV and optical luminosity functions of the LRDs in the field are presented and discussed in Sect.~\ref{sec:ND}; the extrapolated black hole mass and size scales are presented and discussed in Sect.~\ref{BH-hostMass}. Finally, the overall model discussion is presented and summarised in Sects.~\ref{sec:Discussion} and \ref{sec:conc}, respectively.

This work uses the flat $\Lambda$CDM cosmology from \citet{2020A&A...641A...6P}, as implemented in \texttt{astropy.cosmology.planck18}, with $\Omega_{M,0}=0.30966$, $\Omega_{\Lambda,0}=0.69034$ and $H_{0}=\SI{67.7}{km\,s^{-1}\,Mpc^{-1}}$ \citep{astropy:2013, astropy:2018, astropy:2022}. The reported magnitudes are total, aperture-corrected, and expressed in AB magnitudes \citep{1983ApJ...266..713O}.

\section{Data}\label{Photometry}

\begin{figure*}[hbt]
    \centering
    \includegraphics[width=\linewidth]{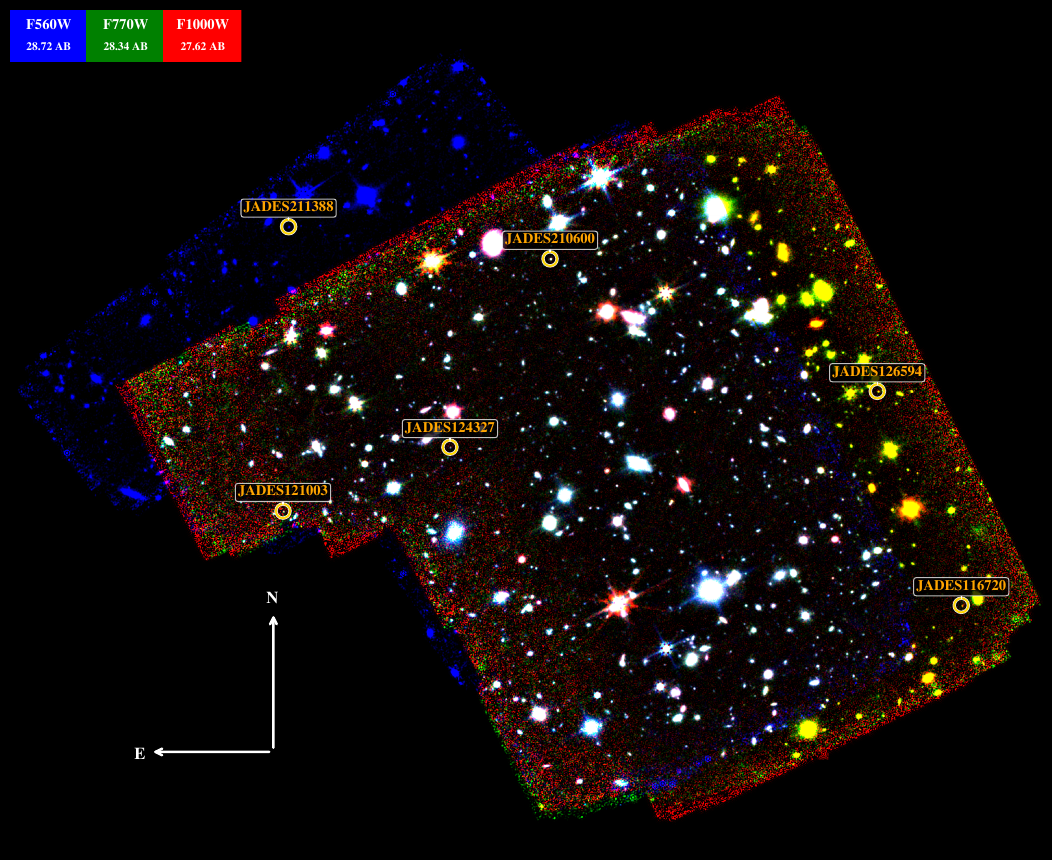}
    \caption{Map showing the locations of all LRDs (highlighted in golden circles) within the MIDIS footprint, with their associated JADES IDs. The corresponding false-colour MIRI filters in the RGB image and their depths are indicated in the top left. The north-east arrows correspond to a scale of \SI{20}{arcsec}.}
    \label{fig:map}
\end{figure*}

This work uses NIRCam images from the JWST Advanced Deep Extragalactic Survey (JADES) DR5 and MIRI near- and mid-infrared images from MIDIS (MIRI Deep Imaging Survey). Both cover the Hubble Ultra Deep Field (HUDF) in GOODS-South (GDS)\citep{Giavalisco,2006AJ....132.1729B}.

\subsection{MIDIS}
MIDIS (Cycle 1, PID \href{https://www.stsci.edu/jwst/science-execution/program-information?id=1283}{1283}) and its follow-up MIDIS-Red (Cycle 3, PID: \href{https://www.stsci.edu/jwst/science-execution/program-information?id=6511}{6511}) are the deepest MIRI observations to date. Both are single-pointing observations. Together, they reach $5\sigma$ point-source depths of 28.72, 28.34, and 27.62 mag in F560W, F770W, and F1000W filters, respectively \citep{2024ApJ...969L..10P, MIDIS_}. The combined survey area is $\SI{7.56}{arcmin^2}$ \citep{MIDIS_}. Östlin et al. (in prep.) will describe the MIDIS-Red data and their reduction.

\subsection{JADES DR5}
The DR5 data contain NIRCam images that are reduced, astrometrically aligned, and mosaicked. Additionally, the JADES archive includes archival HST images \citep{Eisenstein,johnson2026jwstadvanceddeepextragalactic}. The JWST/NIRCam filters span both medium and wide bands, ranging from F090W, F115W, F150W, F182M, F200W, F210M, F277W, F335M, F356W, F410M, F430M, F444W, F460M to F480M \citep{eisenstein2025jadesoriginsfieldnew,2023MNRAS.525.2864O,2023ApJS..268...64W,2025ApJ...979..140W,2026ApJ...997..207L,2024ApJ...965L...6B}. The NIRCam images reached an average $5\sigma$ depth across all filters of 29.41 in the MIDIS field \citep{robertson2026jwstadvanceddeepextragalactic}. 
The HST observations comprise the ACS/WFC F435W, F606W, F775W, and F814W filters, along with the WFC3/UVIS F275W and F336W filters. Together, they reached an average $5\sigma$ depth of 28.23 across all filters \citep{Whitaker_2019,Giavalisco,2006AJ....132.1729B,2011ApJS..197...36K,2016arXiv160600841I}. 

\subsection{Photometry}\label{sec:photometry}
The images are redrizzled to a nominal scale of \SI{0.06}{''/pix} before the detection image is made. The catalogue from \citet{MIDIS_} contains sources from a detection image constructed by stacking the NIRCam Long Wavelength channel images and the MIRI F560W image. By using MIRI bands, potential LRD sources with a weak optical rise can be detected. In short, source detection was performed using a Python wrapper for \texttt{SExtractor} \citep{1996A&AS..117..393B}: \texttt{sep} \citet{Barbary2016}. The extraction parameters and the method are detailed in \citet{MIDIS_}. 

The photometry of all sources in the catalogue is measured with the new DR5 NIRCam images and with the re-reduced MIDIS/MIDIS-Red images, with detection statistics, completeness, and more to be presented in Östlin et al. (in prep.). The detected source aperture photometry was performed with \texttt{Photutils} \citep{bradley_2026_19636730} with circular apertures of radii \SI{0.2}{''} and \SI{0.5}{''}. The errors are estimated using the same method and apertures, but performed on the pipeline-produced variance map. Additionally, the variance maps were scaled to account for underestimated uncertainties introduced by drizzling in each filter following \citet{2002PASP..114..144F}. Since a circular aperture does not contain all the flux of the source, the flux and the uncertainty were then aperture-corrected using the provided PSF models \citep{MIDIS_,2024ApJ...969...27B,eisenstein2025jadesoriginsfieldnew}. The aperture corrections used for a \SI{0.2}{\arcsecond} radius aperture are found in Table~\ref{tab:jwst_aperture_corrections} in Appendix~\ref{sec:aperture_corrections}. This provided good total fluxes for non-resolved sources and constrained measurements for very faint sources, which LRDs are, but will misrepresent fluxes of extended sources. Furthermore, using non-convolved photometry limits blending with neighbouring sources. The photometry was then used to measure colours and fit the SED. 

Galactic dust extinction corrections $A_V$ were estimated assuming $R_V = 3.1$ and using values queried from the \citet{2016A&A...596A.109P} dust map, where the galactic dust emission is segregated from cosmic infrared background anisotropies using generalised needlet internal linear combination, as implemented by \texttt{dustmaps} \citep{2018JOSS....3..695M, Remazeilles_2011}. These values are used in conjunction with the \citet{2023ApJ...950...86G} Milky Way dust law to obtain the wavelength-dependent correction, as implemented by \texttt{dust\_extinction} \citep{Gordon2024}. The galactic dust- and aperture-corrected \SI{0.2}{\arcsecond} photometry of the selected sources is reported in Table~\ref{tab:midis_selection_photometry} located in Appendix~\ref{app:midis_selection_photometry}.

\subsection{Redshifts}
For reliable photometric redshift estimates, statistical uncertainties should be minimised, and PSFs should be matched over the wavelength range used. The total flux measurements (see Sect.~\ref{sec:photometry}) were optimised for compact sources and are unsuitable for photometric redshift estimations of the entire catalogue. Instead, the photometric redshift was fitted using \texttt{EAZY}, with JADES DR5 catalogue PSF-matched aperture of \SI{0.2}{\arcsecond} diameter, found in column `CIRC1' in \texttt{CIRC\_CONV} extension \citep{robertson2026jwstadvanceddeepextragalactic,2008ApJ...686.1503B}. The \citet{Larson_2023} template is used for maximum completeness for the high-redshift sample, following the results of \citet{refId0}. \texttt{EAZY} fits a non-negative linear combination of \citet{Larson_2023} templates in each redshift grid to form a $\chi^2$ distribution at every redshift bin. With a flat prior, the photometric redshift $z_\text{phot}$ is chosen from the maximum of the posterior distribution $\exp(\frac{-\chi^2}{2})$, corresponding to the lowest $\chi^2$ value \citep{My_thesis}. Sources detected in the MIDIS detection image were cross-matched with the DR5 catalogue, and only galaxies present in both catalogues were fitted with \texttt{EAZY}. This minimises contamination from neighbouring sources. 

The detected sources were also cross-matched with the NIRCam/GRISM FRESCO and NIRSpec/PRISM JADES DR4 Spectroscopic catalogue and the DAWN JWST Archive for the spectroscopic redshifts $z_\text{spec}$ \citep{2026MNRAS.tmp..886S,2026MNRAS.tmp..935C,2023MNRAS.525.2864O, DJA}. If $z_\text{spec}$ is available for a source, $z_\text{phot}$ is not used. The $z_\text{spec}$ and $z_\text{phot}$ are reported in Table~\ref{tab:source_summary}. The listed $z_\text{phot}$ is provided along with the 16th and 84th percentiles of each source's posterior distribution. All three $z_\text{phot}$ estimates are consistent with the uncertainties quoted by \citet{robertson2026jwstadvanceddeepextragalactic} for the JADES DR5 Kron-aperture photometric redshifts \citep{Kron_1980}.

\section{Selection}  \label{sec:selection}
\begin{table*} \caption{NIRCam--MIRI colour and compactness selection criteria for $z>6$ LRDs. Each combination corresponds to a redshift regime. The source number count before visual selection in each selection combination is presented, excluding multiply selected sources and assigning them to the highest redshift regime.} \label{tab:selection_criteria} \centering \begin{tabular}{c c c c c c} \hline\hline Combination & Blue criterion & Red criterion & Compactness criterion & Redshift & Total Count\\ 
\hline
1 & $\mathrm{F150W}-\mathrm{F277W} \leq 1.335$ & $\mathrm{F277W}-\mathrm{F560W} \geq 1$ & $C_{\mathrm{F560W}} \leq 2.148$ & $6\leq z <8$ & 5\\
2 & $\mathrm{F150W}-\mathrm{F277W} \leq 1.335$ & $\mathrm{F356W}-\mathrm{F770W} \geq 1$ & $C_{\mathrm{F770W}} \leq 2.326$ & $7\leq z <10$ & 4\\
3 & $\mathrm{F200W}-\mathrm{F356W} \leq 1.268$ & $\mathrm{F444W}-\mathrm{F1000W} \geq 1$ & $C_{\mathrm{F1000W}} \leq 2.607$ & $8\leq z <12$ & 3\\ 
\hline \end{tabular} \end{table*} 
The goal of the strategy is to have a complete sample of LRDs with a range of continuum shapes while also minimising contaminants. LRDs are selected based on the rising continuum in the red optical and falling blue UV continuum.

The adopted selection criterion depends on the object's redshift regime, as determined by the Lyman dropout filters. Photometric redshifts are not used to distinguish between the redshift regimes, keeping the selection model independent to reduce biases.

\subsection{Colour}
The goal of the strategy is to have a complete sample of LRDs with a range of continuum shapes while also minimising contaminants. LRDs are selected based on the rising continuum in the red optical and falling blue UV continuum. To ensure the rise is not due to emission lines, LRD optical ($\beta_\mathrm{opt}$) and UV ($\beta_\mathrm{UV}$) slopes ($f_\lambda\propto \lambda^\beta$) are measured using two broad-band filters, which have either one or two broad-band filters in between. Unlike \citet{2025ApJ...986..126K}, which uses more bands to fit slopes, the method described above is a colour-colour criterion disguised as a method to measure slopes. Slopes measured using only two bands may vary widely and introduce selection bias due to potential emission lines, band depth, and measurement error. This bias is the highest for the bluest band, especially if it is affected by the Lyman-$\alpha$ jump. These concerns were partially mitigated using longer baselines between the filters. 

The UV continuum is measured using the reddest filter blueward of the Balmer break and the bluest filter redward of the Lyman break, maximising the wavelength baseline while retaining at least one wide-band filter between them. To accommodate spectral variability, $\beta_\mathrm{UV}\leq0$ is chosen to allow nearly flat spectral shapes and trace the UV slope.

The relationship between the spectral slope and the observed colour ($c_{ij}$) between filters $i$ and $j$, with apparent magnitudes $m_i$ and $m_j$, is given by
\begin{equation}
 c_{ij} = m_i - m_j = -2.5(\beta + 2)\log_{10}\left(\frac{\lambda_i}{\lambda_j}\right),
 \label{colour_beta_relation}
\end{equation}
where $\lambda_i$ and $\lambda_j$ are the pivot wavelengths of filters $i$ and $j$, respectively. This relation then gives the colour limit for $\beta_{\rm UV}\leq0$, which will be positive for any two filters.

The optical continuum is traced using filters in $\ce{H\alpha}$- and $\ce{H\beta}$-free regions, which are redward of $\ce{H\alpha}$ and blueward of $\ce{H\beta}$. Recent work by \citet{2026arXiv260407138R} and \citet{2026arXiv260220247P} shows that LRDs can range from $\beta_\mathrm{opt}\approx-2$ for the bluest sources to $\beta_\text{opt}\approx2.5$ for the reddest LRDs \citep{barro2026comprehensive}. Hence, to account for the total variation, $\beta_\mathrm{opt}>-2$ is used. corresponding to a optical colour across filters $i$ and $j$ of 0.

However, this flexibility allows many emission-line galaxies to contaminate the selected sample. The NIRSpec-measured $\ce{H\alpha}$ rest-frame equivalent widths (EWs) for $z\gtrsim6$ extreme emission line galaxies are reported to be \SI{1400}{\angstrom} at an average redshift $z\sim 6.55$ \citep{2024MNRAS.535.1796B}. Such EWs correspond to a photometric excess of $\sim\SI{1}{mag}$ when scaled to $z=7$ using the redshift scaling relation of $\mathrm{EW}_{\ce{H\alpha}}\propto (1+z)^{2.1}$ \citep{2026arXiv260407138R,2016MNRAS.460.3587M}. Even with this selection, excess extreme emission-line galaxies can still contaminate the sample, although 80\% of emission-line galaxies are filtered out \citep{Rinaldi_20d24}. This mitigates emission-line contamination by removing star-forming galaxies with blue spectral shapes whose MIRI flux is artificially boosted by high-equivalent-width emission lines.

\subsection{Compactness}

Compactness ($C_i$) is measured only with the MIRI filters that satisfy the red optical colour criteria. The compactness is the ratio of the flux $f_\nu$ in the $\SI{0.5}{\arcsecond}$ and $\SI{0.2}{\arcsecond}$ radii apertures:

\begin{equation}
C_i =
\frac{f_\nu\!\left(\SI{0.5}{\arcsecond}\right)}
{f_\nu\!\left(\SI{0.2}{\arcsecond}\right)}.
\label{compactness_equation}
\end{equation}

MIRI in the redshift range of $z=6$--$12$ probes the same rest-frame continuum as the reddest NIRCam filters would for lower-redshift LRDs of $z=2$--$6$. To account for the filter dependence of the PSF, a filter-dependent compactness threshold is set equal to 1.5 times the aperture-flux ratio measured from the corresponding filter PSF, similar to \citet{2025ApJ...986..126K} and \citet{barro2026comprehensive}.

\subsection{Adopted criteria}

\begin{figure*}[ht]
 \centering
 \includegraphics[width=\linewidth]{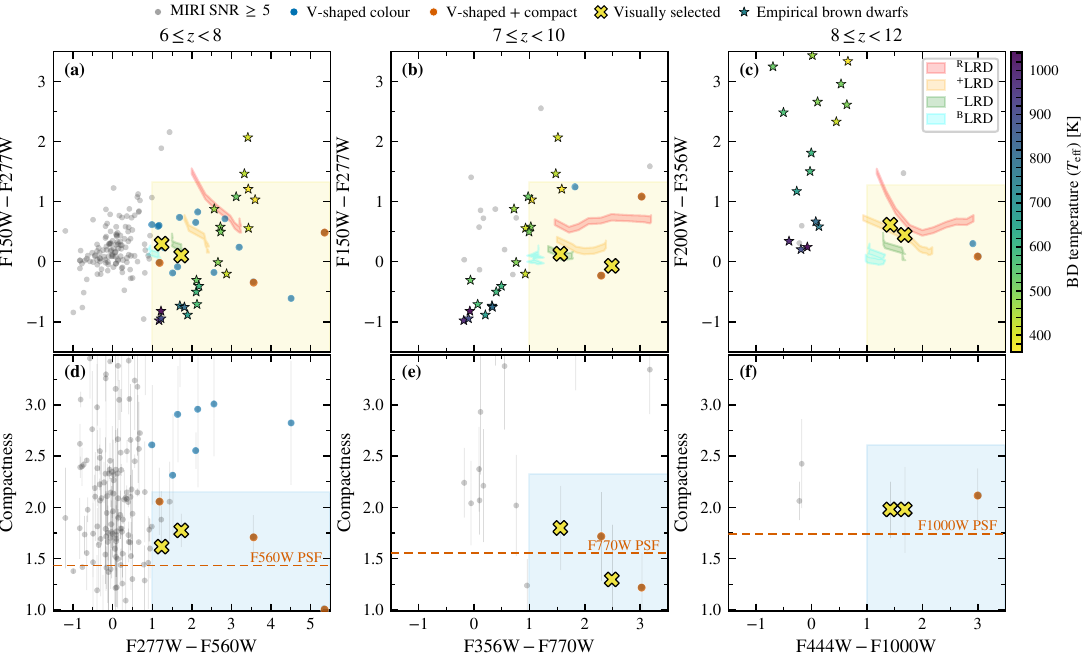}
 \caption{Candidates with only $\mathrm{SNR}_{\mathrm{MIRI}} >5$ are shown in all figures with grey circular markers. Candidates with $\mathrm{SNR}_{\mathrm{MIRI}} >5$ and a V-shape are highlighted with blue circular markers; V-shaped and compact sources with $\mathrm{SNR}_{\mathrm{MIRI}} >5$ are shown with orange circular markers. From the V-shaped and compact candidates with $\mathrm{SNR}_{\mathrm{MIRI}} >5$, the golden-crossed sources are selected as LRD candidates after visual inspection. Panels \textbf{(a), (b),} and \textbf{(c)} represent NIRCam--MIRI colour-colour cuts for all sources with $\mathrm{SNR}_{\mathrm{MIRI}} >5$. \citet{2026arXiv260220247P} LRD templates ${}^{\mathrm{R}}\mathrm{LRD}$,${}^{+}\mathrm{LRD}$, ${}^{-}\mathrm{LRD}$ and ${}^{\mathrm{B}}\mathrm{LRD}$ are highlighted according to the corresponding redshift evolution with synthetic spectral noise corresponding to $\mathrm{SNR}=3$. The yellow-highlighted region indicates the colours sources must have to be V-shaped. Empirical Brown Dwarfs are overplotted with temperature on the colour axis in star markers \citep{Beiler_2024}. Panels \textbf{(d), (e),} and \textbf{(f)} show the NIRCam--MIRI colour compactness for all sources with $\mathrm{SNR}_{\mathrm{MIRI}} >5$. The blue region highlights the compactness and colour requirement for a source to be an LRD. The PSF compactness resolution is shown in the orange dashed line. Sources selected in more than one combination are presented in the higher-redshift selection combination to maintain source uniqueness in each column.} 
 \label{fig:final_selection}
\end{figure*}

The adopted selection criteria are presented in Table~\ref{tab:selection_criteria}, and the number of sources before visual selection is also stated. The blue criterion is designed to allow colours between filters to satisfy $\beta_\mathrm{UV}\leq0$, while the red criterion selects for the red optical continuum. The compactness criterion selects sources that are nearly point-like in the rest-frame optical. In addition to satisfying at least one of the listed colour--compactness combinations, sources were required to have a signal-to-noise ratio $\mathrm{SNR}_{\mathrm{MIRI}} >5$ in the corresponding MIRI filter. Finally, to preferentially select sources at $z \geq 6$ without relying on photometric redshift estimates, this study exploits the Lyman break by imposing a non-detection criterion of $\mathrm{SNR}_{\mathrm{HST}}<3$ in each available HST filter.

To preserve the NIRCam--MIRI-only colour cuts, no NIRCam-only BD colour cuts were imposed; BD contamination was instead removed at the visual-inspection step. Finally, sources selected in multiple combinations are assigned the higher-redshift combination. This ensures sources are generally selected in the corresponding redshift bin for which the particular combination is designed and ensures that no selected source is duplicated. 

\subsection{Selected sample}

\begin{figure*}[ht]
 \centering
 \includegraphics[width=\linewidth]{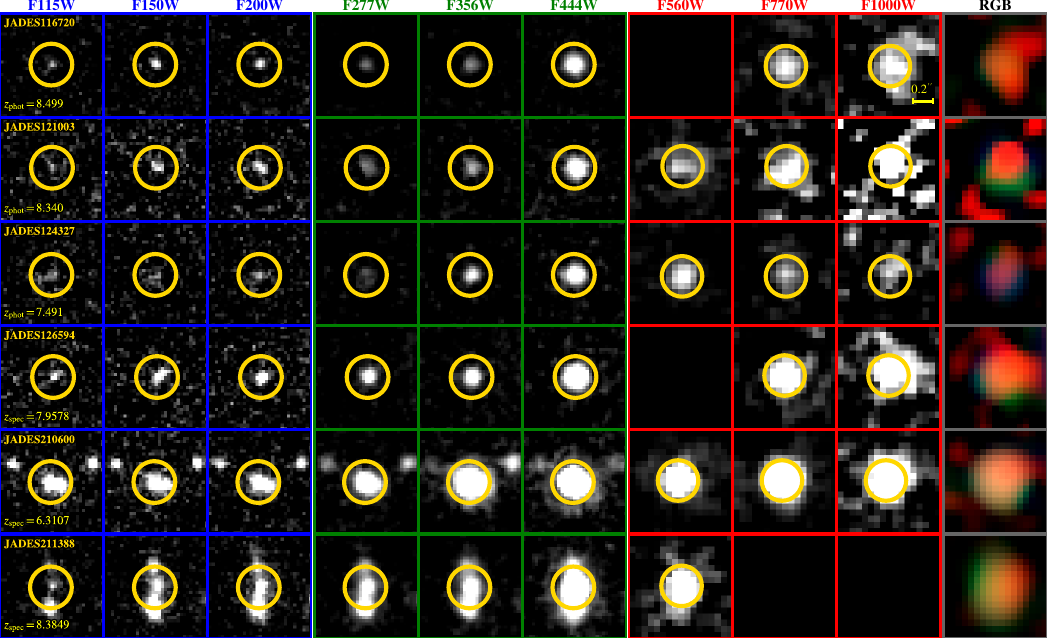}
 \caption{Wide-band filter cutouts ($\SI{1}{\arcsecond}\times\SI{1}{\arcsecond}$) of the final LRD selected sample. IDs are listed in the top-left of the corresponding row, along with the object redshift. Sources with only $z_\mathrm{phot}$ are listed with three decimal places, while $z_\mathrm{spec}$ are listed with four. The cutouts range from the left NIRCam $\mathrm{F115W}$ to the right MIRI $\mathrm{F1000W}$ filter. The corresponding filter names are presented in the bottom right of each cutout. If a filter is unavailable, an empty black cutout is shown. The yellow circle represents the $\SI{0.2}{\arcsecond}$ radius aperture. The final column contains the RGB image constructed from the three reddest available filters for each source.}
 \label{fig:cutouts}
\end{figure*}

The proposed colour cuts in Table~\ref{tab:selection_criteria} are illustrated in Fig.~\ref{fig:final_selection}. All candidates in Fig.~\ref{fig:final_selection} have $\mathrm{SNR}_{\mathrm{MIRI}} >5$, with 169 sources in total, of which 48 had V-shaped colours. Compactness, as shown in the bottom three subplots, was measured in the respective MIRI filters for each source. The resultant sources with the required compactness were 12. The compact, V-shaped sources were visually inspected to reject spurious detections, resulting in six LRD sources, with two in each selection combination. Visual inspection rejected six candidates: one likely extreme emission-line galaxy whose strong $\ce{H\alpha}$ artificially boosts the {F560W} flux, one cosmic-ray artefact, two PSF diffraction-spike artefacts, and two sources with unreliable photometry and underestimated errors. The latter five are at the edge of the MIRI detector and are observing or photometry failures, not associated science contaminants. Cutouts of rejected sources are shown in Appendix~\ref{sec:rejected_sources_from_visual}. 
\begin{table}[!hb]
    \centering
    \caption{Coordinates and redshifts of the six MIDIS LRDs.
    The dashed entries indicate unavailable values.}
    \label{tab:source_summary}
    \renewcommand{\arraystretch}{1.2}
    \begin{tabular*}{\columnwidth}{@{\extracolsep{\fill}}lrrcc@{}}
        \hline\hline
        ID & RA (deg) & Dec (deg) & $z_{\mathrm{spec}}$ & $z_{\mathrm{phot}}$ \\
        \hline
        JADES116720 & 53.13870 & $-27.79248$ & --     & $8.499_{-0.260}^{+0.203}$ \\
        JADES121003 & 53.18393 & $-27.78691$ & --     & $8.340_{-0.226}^{+0.311}$ \\
        JADES124327 & 53.17279 & $-27.78315$ & --     & $7.491_{-0.246}^{+0.450}$ \\
        JADES126594 & 53.14430 & $-27.77986$ & 7.9578 & -- \\
        JADES210600 & 53.16612 & $-27.77204$ & 6.3107 & -- \\
        JADES211388 & 53.18354 & $-27.77014$ & 8.3849 & -- \\
        \hline
    \end{tabular*}
\end{table}
The final visually selected sources are shown in Fig.~\ref{fig:cutouts}. Sources at higher redshifts are also detected in the lower-redshift colour cut, showing the flexibility of the selection criteria to detect LRDs across overlapping redshift regimes.

The sources were also checked for variability in the three epochs of F1000W frames. Objects with a F1000W footprint show no statistically significant photometric variability.

\subsection{Comparison with previous selection}
All photometrically selected $z>6$ LRDs with NIRCam-only selection in the MIDIS footprint are found using the selection presented here. These are JADES211388, JADES126594, JADES210600, JADES124327 found in the shallower SMILES survey \citep{Pérez-González_2024}, and JADES116720 \citep{2025ApJ...986..126K}. JADES121003 is the only unidentified LRD candidate in the sample.

\citet{2025ApJ...995...21T} use a shorter baseline of $\mathrm{F444W} - \mathrm{F770W} > 1.5$, whose rest-frame optical slope is $\beta_{\mathrm{opt}}>0.51$. This slope can be used to calculate the colours for combination 3 for comparison. Using Eq.~\eqref{colour_beta_relation}, the red criterion of \citet{2025ApJ...995...21T} becomes $\mathrm{F444W} - \mathrm{F1000W} > 2.2$, which is redder than that presented in Table~\ref{tab:selection_criteria}. \citet{2026arXiv260407138R} show that this leads to losing a significant population of LRDs and biasing the sample toward the reddest LRD types \citep{2026arXiv260220247P}.

\subsection{Brown dwarf contamination}

Low-luminosity broad-band colour-selected AGN studies are often contaminated by Brown Dwarfs (BDs) as the $\SI{1}{\mu m}$ feature often mimics the Lyman-$\alpha$ break feature of AGN at $z\approx 6\text{--}8$ \citep{10.1093/mnras/stu029, Hainline_2024, DavyKirkpatrick_2011}. Furthermore, BDs can also mimic the characteristic V-shaped SED of LRDs at these redshifts due to molecular absorption \citep{Langeroodi_2023}. This feature is strongly driven by temperature, particularly in ultra-cool T- and Y-class BDs with effective temperatures ($T_\mathrm{eff}$) in the range of $500\text{--}\SI{1200}{K}$ \citep{burgasser2014spexprismlibrary1000, Labbe_2025, Beiler_2024}.

The literature suggests many colour-cut strategies to remove BD contamination. Examples include $\mathrm{F115W}-\mathrm{F200W} > -0.5$ suggested by \citet{2024ApJ...964...39G}, $\mathrm{F150W}-\mathrm{F200W} < 0.25$ suggested by \citet{Langeroodi_2023}. More recently, \citet{Hainline_2026} looked at a much larger sample of ultra-cool T- and Y-class BD locus in the NIRCam colour-colour space, suggesting BDs lie over the $\mathrm{F277W}-\mathrm{F444W}>0.4(\mathrm{F115W}-\mathrm{F277W})+1.9$ space.

\begin{figure}[hbt]
 \centering
 \includegraphics[width=\linewidth]{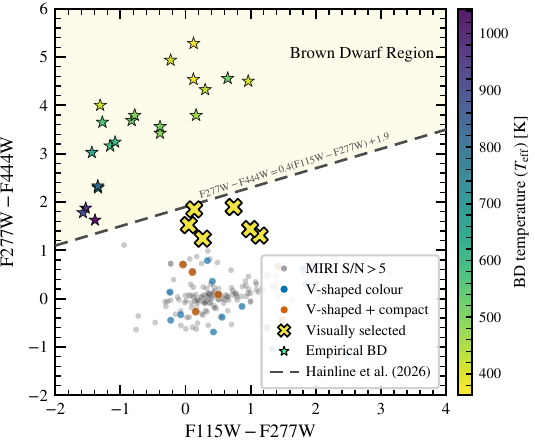}
 \caption{Pure NIRCam segregation of BD from the selected sources. The sources follow the same labelling as Fig.~\ref{fig:final_selection}. The dashed line represents the Brown Dwarf segregation line \citet{Hainline_2026}, with sources above it being Brown Dwarfs. Empirical T- and Y-class BDs as well as their effective temperatures are shown as coloured stars \citep{Beiler_2024}.}
 \label{fig:BD_check}
\end{figure}

Synthetic colours of spectroscopically confirmed BDs across various effective temperatures are also highlighted alongside the colour cuts \citep{Beiler_2024, Beiler_2025}. Figure~\ref{fig:final_selection} shows that correcting for BD contamination is important, particularly for combination 1 (Table~\ref{tab:selection_criteria}), as 18/22 BDs fall within the colour cuts. However, in combination 3, all brown dwarfs fall outside the selection area. The fortunate lack of BDs in the sample is further highlighted in Fig.~\ref{fig:BD_check}, where only the NIRCam BD colour cut was performed using \citet{Hainline_2026}. All empirical BDs from \citet{Beiler_2024} are above the \citet{Hainline_2024} criterion, while all MIDIS sources are below. The sources were also cross-verified with a list of known BDs in the MIDIS field from \citet{Hainline_2024}, which showed no matches. Furthermore, the expected number of BDs is less than unity for the MIDIS footprint \citep{Chen_2025, Hainline_2026}. Together with the fact that no BD was found during visual inspection, the results of Fig.~\ref{fig:BD_check} are expected. When using the NIRCam--MIRI selection in Table~\ref{tab:selection_criteria}, one should be aware of possible contamination, as seen in Fig.~\ref{fig:final_selection}. 

\subsection{Comparison with LRD templates}

\begin{figure*}[!ht]
    \centering
    \includegraphics[width=\linewidth]{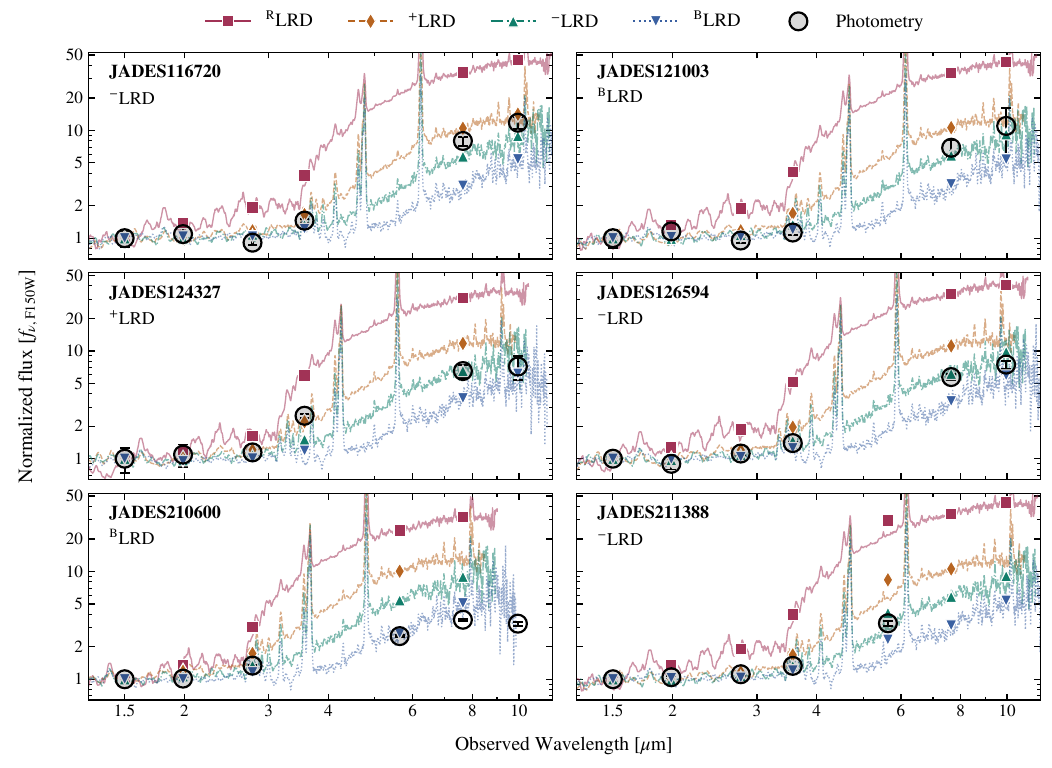}
    \caption{F150W flux-normalized \citet{2026arXiv260220247P} templates are compared to the various LRDs plotted in the observed-frame wavelength. The markers represent the wide-band synthetic photometry using bands available for each LRD. The circular markers represent the MIDIS LRD photometry; filled markers are used for $\chi^2$ calculations, while unfilled markers are not due to incomplete template data in the filter throughput.}
    \label{fig:lrd_template_comparison}
\end{figure*}

For comparison, the LRD templates from \citet{2026arXiv260220247P}
(ordered from red to blue,${}^{\mathrm{R}}\mathrm{LRD}$
$\rightarrow{}^{+}\mathrm{LRD}$$\rightarrow{}^{-}\mathrm{LRD}$$\rightarrow{}^{\mathrm{B}}\mathrm{LRD}
$), shifted across the appropriate redshift with $\mathrm{SNR}=3$ synthetic noise, are also plotted in Fig.~\ref{fig:final_selection}. The colour of each template represents LRDs with different Balmer break strengths. The reddest template is the most BH$^\star$-like, while the bluest template is the most power-law-like. 

The redshift evolution tracks of the various LRD templates fall well within the colour selection of the respective combination. The redshift range of the tracks follows values above the corresponding plot, starting from the top right for the lowest redshift. This shows that new LRDs can be found in other NIRCam--MIRI fields, with diversity. The visually selected LRDs fall generally in the ${}^{+}\mathrm{LRD}$ and ${}^{-}\mathrm{LRD}$ tracks suggesting no potential BH$^\star$ in this sample. 
\begin{table}[hb]
\caption{Template $\chi^2$ for the six MIDIS LRDs. Boldface marks the minimum in each source and hence corresponds to the most representative template.}
\label{tab:lrd_template_chi2}
\centering
\setlength{\tabcolsep}{4pt}
\begin{tabular}{@{}lccccc@{}}
\hline\hline
Source &  ${}^{\mathrm{R}}\mathrm{LRD}$ & ${}^{+}\mathrm{LRD}$
             & ${}^{-}\mathrm{LRD}$ & ${}^{\mathrm{B}}\mathrm{LRD}$ \\
\hline
JADES116720 &  3506.4   & 49.1          & \textbf{26.9} & 78.9 \\
JADES121003 &  3566.7   & 129.6         & 21.0          & \textbf{13.0} \\
JADES124327 &  2045.4   & \textbf{45.9} & 102.1         & 193.4 \\
JADES126594 &  20689.9  & 542.1         & \textbf{7.8}  & 68.5 \\
JADES210600 &  208537.3 & 23697.7       & 3281.6        & \textbf{313.5} \\
JADES211388 &  83454.7  & 1812.3        & \textbf{39.4} & 214.2 \\
\hline
\end{tabular}

\end{table}

A quantitative comparison was performed to confirm which of the LRD templates these closely resemble. For this, the ${}^{\mathrm{R}}\mathrm{LRD},\, ^{+}\mathrm{LRD},\, ^{-}\mathrm{LRD},\text{and } ^{\mathrm{B}}\mathrm{LRD}$ templates were each redshifted to the source redshift. Then the templates were rebinned to the measured filters for each sample before normalising to the F150W filter, with uncertainties propagated through. The $\chi^2$ was constructed using the difference between the source data and the template rebinned fluxes. The lowest $\chi^2$ is presented in Table~\ref{tab:lrd_template_chi2} and plotted in Fig.~\ref{fig:lrd_template_comparison}. To minimise contamination from emission lines and constrain the continuum shape, the analysis was restricted to wide-band filters. The number of filters included in the $\chi^2$ calculation matched the number of wide-band filters shown in Fig.~\ref{fig:cutouts}. 

Although most LRDs tend to be ${}^{+}\mathrm{LRD}$ and ${}^{-}\mathrm{LRD}$ in Fig.~\ref{fig:final_selection}, the results in Table~\ref{tab:lrd_template_chi2} show that two are closest to ${}^{\mathrm{B}}\mathrm{LRD}$, three are closest to ${}^{\mathrm{-}}\mathrm{LRD}$ while only one is ${}^{\mathrm{+}}\mathrm{LRD}$. None have strong Balmer breaks such as the ${}^{\mathrm{R}}\mathrm{LRD}$ template corresponding to a BH$^\star$.

\section{SED models}
\label{sec:models}
The SEDs of the colour-selected LRDs were modelled using the Bayesian inference framework \texttt{PROSPECTOR} with the stellar population synthesis from \texttt{FSPS} \citep{2010ascl.soft10043C,2010ApJ...712..833C,2010ApJ...708...58C,2009ApJ...699..486C,2021ApJS..254...22J}. The simple stellar populations (SSPs) generated by \texttt{FSPS} are based on the MILES stellar libraries and employ MIST isochrones and stellar evolutionary tracks \citep{2016ApJ...823..102C, Dotter_2016, 2006MNRAS.371..703S}. The Initial Mass Function follows \citet{2003PASP..115..763C}. The models, described in Table~\ref{tab:my-table}, contain no broad AGN emission lines; because photometry alone cannot constrain emission lines, the filters containing the strongest emission lines are masked for each model. The following sections describe the individual models in detail. 

\begin{table*}[htb]
\centering
\caption{Free parameters adopted for the star-forming (SF),
gas obscured AGN (GOA), and dust obscured AGN (DOA) models.
The GOA and DOA sections list the additional parameters introduced
relative to the SF model. All logarithms are base 10.}
\label{tab:my-table}

\renewcommand{\arraystretch}{1.3}
\setlength{\tabcolsep}{5pt}

\begin{tabularx}{\textwidth}{
    @{}
    >{\centering\arraybackslash}p{0.20\textwidth}
    X
    >{\centering\arraybackslash}p{0.23\textwidth}
    @{}
}
\hline\hline
Free parameter & Description & Prior \\
\hline

\multicolumn{3}{c}{\textbf{Star-forming model}} \\
\hline

$\log_{10}(M_{\star,\mathrm{formed}}/M_\odot)$
&
Total stellar mass formed across all star-formation-history bins.
&
$\mathrm{Uniform}(7,12)$
\\

$z_{\mathrm{frac},i}$
&
distribution of stellar mass formed in $i$th SFH bin, for $N$ number of SFH bins and
\(i=1,\ldots,N-1\).
&
$\mathrm{Beta}(1,N-i)$
\\

$\log_{10}(Z_\star/Z_\odot)$
&
Stellar metallicity relative to the solar metallicity.
&
$\mathrm{Uniform}(-2.0,0.2)$
\\

$A_{V,\mathrm{host}}$
&
Host-galaxy attenuation at the rest-frame \(V\)-band normalisation
wavelength of \SI{5500}{\angstrom}, in magnitudes.
&
$\mathrm{Uniform}(0,4)$
\\

$n_{\mathrm{host}}$
&
Power-law slope of the host-galaxy dust attenuation curve.
&
$\mathrm{Uniform}(-1.0,0.4)$
\\

\hline
\multicolumn{3}{c}{\textbf{Dust obscured AGN model}} \\
\hline

$\log_{10}(f_{\mathrm{AGN}})$
&
Logarithmic ratio between the intrinsic AGN and stellar flux densities
at the rest-frame normalisation wavelength of
\SI{5500}{\angstrom},
$f_{\mathrm{AGN}}
 = f_{\nu_0,\mathrm{AGN}}/f_{\nu_0,\star}$.
&
$\mathrm{Uniform}
 \left[-\log_{10}(9),\,3\right]$
\\

$A_{V,\mathrm{AGN}}$
&
Additional \(V\)-band attenuation, in magnitudes, produced by the
AGN-specific dust screen.
&
$\mathrm{Uniform}(0,4)$
\\

$n_{\mathrm{AGN}}$
&
Power-law slope of the AGN-specific dust attenuation curve.
&
$\mathrm{Uniform}(-1.8,0.8)$
\\

\hline
\multicolumn{3}{c}{\textbf{Gas obscured AGN model}} \\
\hline

$T_{\mathrm{bb}}\,[\mathrm{K}]$
&
Temperature of the blackbody.
&
$\mathrm{Uniform}
 \left(
 3000,
 6000
 \right)$
\\

$\log_{10}f_{\mathrm{bb}}$
&
Logarithmic ratio between the intrinsic blackbody and stellar flux
densities at the rest-frame normalisation wavelength of
\SI{5500}{\angstrom},
$f_{\mathrm{bb}}
 = f_{\nu_0,\mathrm{bb}}/f_{\nu_0,\star}$.
&
$\mathrm{Uniform}(-6,2)$
\\

\hline
\end{tabularx}

\end{table*}

\subsection{Star-forming host galaxy}
\label{SF ds}
The pure star-forming model (SF) consists of stellar emission, nebular emission, and dust attenuation. The stellar population is modelled with a simplified version of the \texttt{Prospector-$\alpha$} model as described below \citep{Leja_2017}.

The star formation history (SFH) is modelled non-parametrically with flat Dirichlet priors. The SFH is represented by 5 logarithmically spaced stellar mass-forming age bins. The widths of the first and last bins are \SI{10}{Myr} and \SI{10}{\%} of the age of the universe at the source redshift, respectively. The three intermediate bins are logarithmically spaced in time to maximise the temporal resolution of the SSP populations \citep{2006MNRAS.365...46O}. Using photometric data of similar quality and rest wavelength coverage, \citet{Leja_2019} showed that using more than four bins did not improve the quality of the recovered SFHs. Therefore, five bins provide the necessary temporal resolution while also minimising model parameters.

The final bin width is \SI{10}{\%} of the age of the Universe at the object's redshift, as it permits a maximally old stellar population for all objects \citep{Leja_2019}. The youngest bin traces massive short-lived stars that produce most of the ionising radiation. This bin constrains the nebular emission and provides a measurement of the instantaneous star formation rate (SFR) \citep{Kennicutt_2012, Byler_2017}. This type of model avoids imposing a restrictive SFH on exotic objects such as LRDs.

The dust attenuation $A_V$ is modelled as a Calzetti law with a fixed $\SI{2175}{\angstrom}$ UV bump, modelled by a Drude profile with a flexible power-law slope $n$ \citep{2000ApJ...533..682C, Noll_2009,1986ApJ...307..286F}. The slope of the dust law varies, as both radiative-transfer zoom-in simulations and observations of galaxies at $z>6$ show that the slope differs significantly from the local Calzetti law \citep{Kriek_2013, Narayanan_2018}. Furthermore, observational evidence suggests that attenuation flattens at higher redshifts due to the prevalence of large grains newly formed in supernova ejecta, with minimal reprocessing in the interstellar medium because of short cosmic timescales \citep{2025NatAs...9..458M, Makiya_2022}. Finally, strong observational evidence for rapid carbonaceous grain formation within the first billion years at $z>6$ motivated including the UV bump \citep{Ormerod_2025, Witstok_2023}.
Dust emission is not considered, as F1000W at $z=6$ probes rest-frame $\approx\SI{1.4}{\mu m}$, where the contribution from dust emission is expected to be negligible \citep{Leja_2017}. 

Nebular line and continuum emission is precomputed in a grid using \texttt{CLOUDY} through \texttt{FSPS} \citep{2025RMxAA..61c.120G}. The grid parameters are (i) the SSP ages, (ii) gas-phase metallicity, and (iii) the ratio of ionising photons to the total
hydrogen density, defined as the ionisation parameter $\log{U}$. The gas-phase metallicity $Z_g$ is set equal to the model stellar metallicity $Z_\star$. Further details are provided in \citet{Byler_2017}. This model assumes an ionising escape fraction to be zero ($f_\mathrm{esc}=0$). This is reasonable, as radiative transfer modelling of LRDs using \texttt{SIROCCO} yields a weighted mean of $\sim0.01$ \citep{2026arXiv260825021M}. Recent studies show strong evidence for $f_\mathrm{esc}=0$ for the majority of galaxies at $5<z<10$ \citep{2026A&A...707A.352G}. Furthermore, with only $f_\mathrm{esc}\sim0.01$, this would have no significant impact on the nebular continuum or the EW of the emission lines.

Since the filters containing the strongest emission lines are masked, the ionisation parameter is fixed to $\log{U}=-2$, following \citet{Leja_2017}. The ionisation parameter is primarily constrained by forbidden emission-line ratios, such as those involving different ionisation states of the same element \citep{Kewley_2002}, which broad-band photometry alone constrains poorly \citep{Leja_2017}. As a consistency check, treating $\log{U}$ as a free parameter did not significantly affect the inferred physical parameters. The intergalactic medium (IGM) attenuation is modelled using the default \texttt{PROSPECTOR} setting, following \citet{1995ApJ...441...18M}. This model has 8 free parameters to describe the pure SF galaxy and is summarised in Table~\ref{tab:my-table}.

\subsection{Dust obscured AGN}\label{DOA_AGN_theory}
In the Dust Obscured AGN (DOA) model, a deeply dust-embedded AGN accretion disc is added to the SF model from Sect.~\ref{SF ds}.

Similar to \citet{wang2025}, the accretion disc in the UV and optical is modelled as a broken power law. The best-fit slopes of the power law are adopted from \citet{10.1093/mnras/stab2586}. The power law slopes are empirically constructed from spectral stacks of $0<z<5$ type 1 quasars from SDSS–UKIDSS–WISE observations. This stack accurately reproduces colours of $z>5$ quasars. The accretion disc SED is corrected for host-galaxy contamination and contains no emission lines. The power-law slopes are fixed, since the wavelength range probes the Rayleigh–Jeans tail of the blackbody emission \citep{wang2025}. The AGN contribution is parametrised by the pre-attenuated ratio of AGN to stellar flux densities at rest-frame \SI{5500}{\angstrom}. The accretion disc SED contains no dust emission. 

The accretion disc emission is further attenuated by the same diffuse dust component as the host galaxy, with an additional attenuation component representing the reddening observed in dust-embedded quasars. The AGN attenuation curve is parametrised similarly to that of the host galaxy, with a power-law slope, $n_{\mathrm{AGN}}$, and an additional AGN-specific attenuation, $A_{V,\mathrm{AGN}}$, that affects only the accretion disc emission. The foreground dust screen is intended to approximate a line of sight that is not strictly face-on to the AGN accretion disc emission. This parametrisation is formulated to be independent of the assumed foreground dust geometry.

This model has three additional free parameters compared to the host galaxy model. Table~\ref{tab:my-table} describes the full set of parameters and priors for the DOA model. 

\subsection{Gas obscured AGN} \label{GOA_AGN_theory}
In the Gas Obscured AGN (GOA) model, a deeply gas-embedded AGN accretion disc is added to the SF model from Sect.~\ref{SF ds}. The gas is optically thick to radiation blueward of the Balmer break from the central AGN. It is modelled as a blackbody with a unitary covering factor \citep{2025ApJ...980L..27I}. This is a simplified black hole star (BH$^\star$) model, similar to \citet{merida2026testing}, without a throughput to describe the effects of opacity close to and blueward of the Balmer break. Without spectra covering the Balmer break, modelling the change in opacity would not be possible \citep{Liu_2025}. The blackbody temperature ($T_\mathrm{BB}$) is not the true temperature but an effective colour temperature. Since this model has no UV contribution, any UV leakage from the AGN would render it unphysical. Due to the limited photometry, it is difficult to build a more complicated model that allows for AGN leakage in the UV or a modified blackbody. Since most of an LRD's bolometric luminosity originates in the optical and NIR, estimating the bolometric luminosity from a blackbody fit to this continuum should be sufficient \citep{Greene_2026_k}.

Two competing theories explain line emission and how radiation is processed within the gas cocoon around the black hole. The $\mathrm{BH}^{\star}$ model is an optically thick gaseous envelope whose reprocessed emission produces a stellar-like optical continuum \citep{2025ApJ...980L..27I, Naidu2026}. The photons emitted deep within this gas must lose their information through absorption and re-emission by the "stellar" atmosphere. The emission lines may originate on the surface of the photosphere, where collisional excitation and recombination populate $n\ge3$ hydrogen levels \citep{degraaff2026littlereddotshost, Torralba_2026}. This is analogous to the stellar chromosphere of cool stars, which emit Balmer photons \citep{Walkowicz_2009}. Alternatively, \citet{Asada_2026} favour photoionisation of the outer layer by young massive stars which surround the photosphere. The alternative theory suggests that the continuum is not a true blackbody and therefore does not reprocess photons into a maximum-entropy distribution. Thus, electron-scattered light from the central BLR can escape with minimal destruction \citep{SIRROCCO, Sneppen_cacooon_sirrroco}. Since broad-band photometry cannot constrain the evidence for electron scattering, testing various self-consistent models is outside the scope of this study. The descriptive model used in GOA is a continuum approximation that applies to the two theories above. 

The emergent envelope emission is modelled as a single-temperature blackbody \citep{planck1914theory}. In addition, it includes a scaling factor defined as the ratio of the unattenuated blackbody emission to the stellar flux density at \SI{5500}{\angstrom}, $\log{f_{\mathrm{BB}}}$. The radiation emerging from the GOA is modelled as a combination of blackbody and stellar components from the host galaxy, both of which go through a dust screen. This model has 2 free parameters to describe the gas envelope, in addition to the 8 host galaxy parameters. Table~\ref{tab:my-table} describes the full set of parameters and priors for the GOA model.

\section{Modelling results}\label{sec:modelling results}
The Bayesian Information Criterion (BIC) is a statistic used to compare models \citep{Schwarz_1978}. A model is said to have positive evidence against the model with the higher BIC if the difference in BIC $\Delta\mathrm{BIC}\ge2$. If the difference $\Delta\mathrm{BIC}\ge5$, the model is said to have strong evidence against the model with the higher BIC. 

All the models were run using an MCMC method with 128 walkers and 1280 steps with \texttt{emcee} wrapped by \texttt{PROSPECTOR} \citep{ForemanMackey_2013}. There were three initial burn-ins, with steps of 128, 256, 384.

\begin{figure*}[h!tb]
 \centering
 \includegraphics[width=\linewidth]{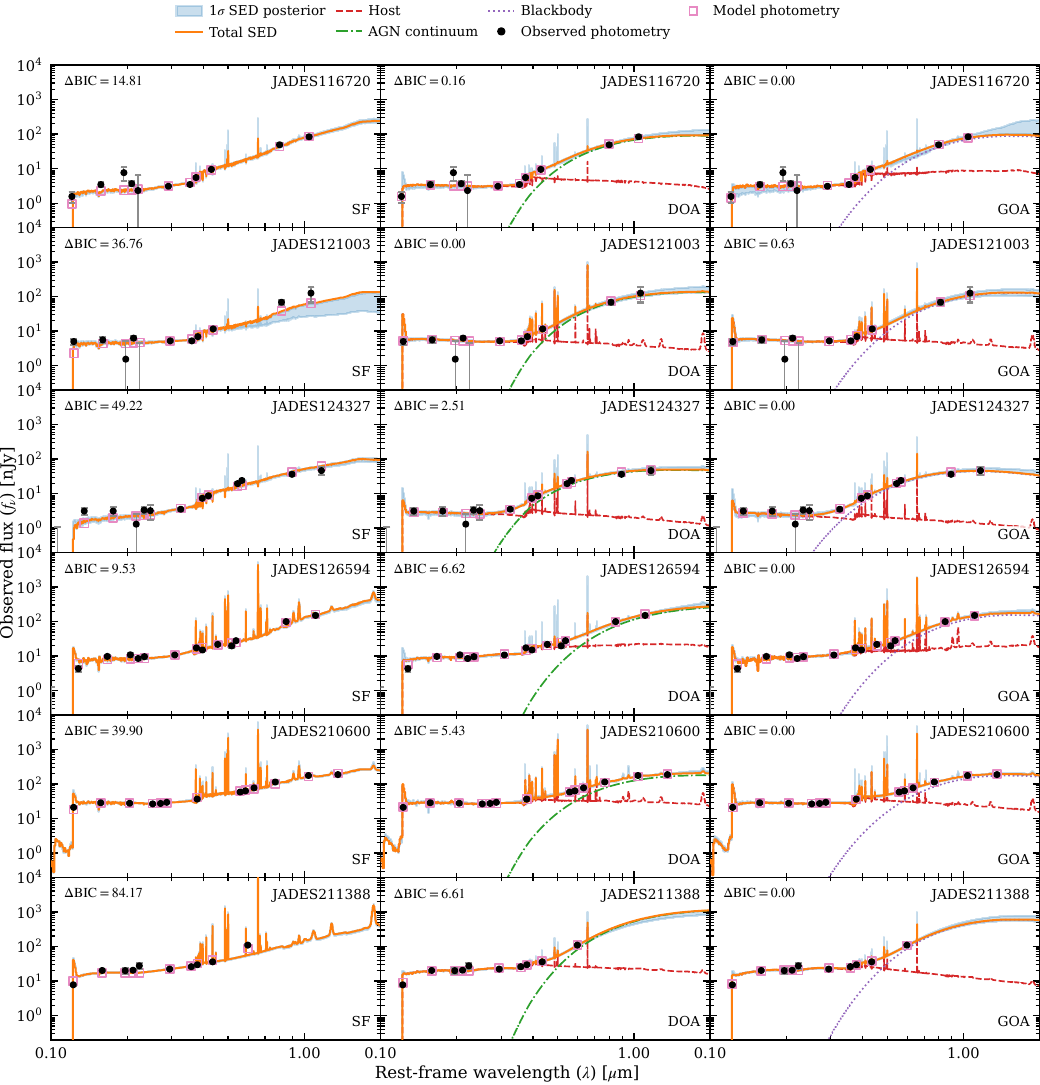}
 \caption{Observed model flux from SED fits to observed photometry in rest-frame wavelength. The observed photometry is plotted as black markers with their respective one-$\sigma$ error bars while the model photometry is represented by a pink box. The rows represent the six objects. The columns represent different models with SF on the left, DOA in the middle, and GOA on the right. The orange line represents the total MAP SED from model components with the blue region highlighting the 68th percentile of the marginalised SED distribution. The SF model, or host, only consists of dust-attenuated host galaxy emission containing nebular and stellar emission. The DOA model consists of a host in the red dashed line plus a green dotted-dashed line representing the attenuated intrinsic double power law SED. The GOA model consists of a host and a dotted black line representing the host-attenuated blackbody-like continuum. The object ID is marked on the top right in each panel, the $\Delta\mathrm{BIC}$ with respect to the lowest BIC value across the row is marked on the top left, and finally the model type is marked on the bottom right of each panel. $\Delta\mathrm{BIC}=0.00$ is the model with the lowest $\mathrm{BIC}$.}
 \label{fig:Fitting_Results_common}
 
\end{figure*}

\begin{table}[hb]
    \centering
    \caption{Model comparison using $\Delta\mathrm{BIC}$ for the SF, DOA, and GOA models. The $\Delta\mathrm{BIC}$ values are calculated relative to the model with the lowest BIC. The favourability of the models is visualised by colour-coding the $\Delta\mathrm{BIC}$ values. Models with positive evidence against them ($\Delta\mathrm{BIC}\geq2$) are coloured red. If statistically comparable models ($\Delta\mathrm{BIC}<2$) are present, they are coloured yellow along with the minimum-BIC model. If there are no statistically comparable models for a source, the alternative models are disfavoured, and the minimum-BIC model is coloured green.}
    \label{tab:delta_bic}

    \begin{tabular}{lccc}
        \hline\hline
        \multirow{2}{*}{ID} & \multicolumn{3}{c}{$\Delta\mathrm{BIC}$} \\
                            & SF & DOA & GOA \\
        \hline
        JADES116720 & \cellcolor[HTML]{FE0000}14.81
                    & \cellcolor[HTML]{F8FF00}0.16
                    & \cellcolor[HTML]{F8FF00}0.00 \\
        JADES121003 & \cellcolor[HTML]{FE0000}36.76
                    & \cellcolor[HTML]{F8FF00}0.00
                    & \cellcolor[HTML]{F8FF00}0.63 \\
        JADES124327 & \cellcolor[HTML]{FE0000}49.22
                    & \cellcolor[HTML]{FE0000}2.51
                    & \cellcolor[HTML]{32CB00}0.00 \\
        JADES126594 & \cellcolor[HTML]{FE0000}9.53
                    & \cellcolor[HTML]{FE0000}6.62
                    & \cellcolor[HTML]{32CB00}0.00 \\
        JADES210600 & \cellcolor[HTML]{FE0000}39.90
                    & \cellcolor[HTML]{FE0000}5.43
                    & \cellcolor[HTML]{32CB00}0.00 \\
        JADES211388 & \cellcolor[HTML]{FE0000}84.17
                    & \cellcolor[HTML]{FE0000}6.61
                    & \cellcolor[HTML]{32CB00}0.00 \\
        \hline
    \end{tabular}
\end{table}

The resulting fits favour the GOA and DOA over the SF model with $\Delta\mathrm{BIC}>9$. However, when comparing the DOA and GOA modelling results, JADES211388, JADES126594, and JADES210600 show strong evidence for the GOA over the DOA model with $\Delta\mathrm{BIC}\ge5.43$. On the contrary, no single source shows any evidence for either AGN model over the other. JADES124327 with $\Delta\mathrm{BIC}=2.51$ shows weaker but positive evidence for the GOA model over the DOA. JADES116720 and JADES121003 have negligible evidence with $\Delta\mathrm{BIC}<2$ \citep{Kass_1995}. The fit statistics are presented in the relevant figures below and are summarised in Table~\ref{tab:delta_bic}. The marginalised posterior distribution is described in Table~\ref{tab:posterior_all_models}.

\begin{table*}[h!bt]
\caption{
Posterior constraints for the pure SF, DOA, and GOA models.
The quoted values are posterior medians, with lower and upper
uncertainties corresponding to the 16th and 84th percentiles,
respectively. 
Parameters not applicable to a given model are indicated by an en dash.
}
\label{tab:posterior_all_models}

\centering
\scriptsize
\setlength{\tabcolsep}{3pt}
\renewcommand{\arraystretch}{1.2}
\resizebox{\textwidth}{!}{%
\begin{tabular}{
@{}
ll
cccc
@{\hspace{5pt}}
ccc
@{\hspace{5pt}}
cc
@{}
}
\hline\hline

& &
\multicolumn{4}{c}{Stellar and host-galaxy parameters} &
\multicolumn{3}{c}{DOA parameters} &
\multicolumn{2}{c}{GOA parameters}
\\

\cline{3-6}
\cline{7-9}
\cline{10-11}

ID &
Model &
$\log_{10}(Z_{\star}/Z_{\odot})$ &
$\log_{10}(M_{\star}/M_{\odot})$ &
$n_{\mathrm{host}}$ &
$A_{V,\mathrm{host}}$ &
$\log_{10}(f_{\mathrm{AGN}})$ &
$A_{V,\mathrm{AGN}}$ &
$n_{\mathrm{AGN}}$ &
$T_{\mathrm{BB}}$ &
$\log_{10}(f_{\mathrm{BB}})$
\\

& &
&
&
&
&
&
&
&
[K] &
\\
\hline

JADES116720
& \textbf{SF}
& $-0.274^{+0.109}_{-0.119}$
& $9.879^{+0.087}_{-0.093}$
& $0.392^{+0.006}_{-0.013}$
& $3.355^{+0.178}_{-0.164}$
& --
& --
& --
& --
& --
\\
& \textbf{DOA}
& $-1.183^{+0.545}_{-0.536}$
& $8.332^{+0.214}_{-0.208}$
& $0.267^{+0.104}_{-0.260}$
& $0.177^{+0.376}_{-0.139}$
& $1.757^{+0.175}_{-0.158}$
& $3.228^{+0.420}_{-0.368}$
& $-1.621^{+0.179}_{-0.126}$
& --
& --
\\
& \textbf{GOA}
& $-0.304^{+0.164}_{-0.323}$
& $9.613^{+0.296}_{-1.120}$
& $0.383^{+0.014}_{-0.059}$
& $2.737^{+0.653}_{-2.355}$
& --
& --
& --
& $3688^{+1176}_{-391}$
& $-0.758^{+1.016}_{-3.483}$
\\
\hline

JADES121003
& \textbf{SF}
& $-0.234^{+0.091}_{-0.068}$
& $9.083^{+0.185}_{-0.224}$
& $0.387^{+0.010}_{-0.029}$
& $1.701^{+0.519}_{-0.729}$
& --
& --
& --
& --
& --
\\
& \textbf{DOA}
& $-1.600^{+0.309}_{-0.272}$
& $8.189^{+0.163}_{-0.196}$
& $0.204^{+0.151}_{-0.368}$
& $0.105^{+0.220}_{-0.080}$
& $1.962^{+0.135}_{-0.129}$
& $3.391^{+0.343}_{-0.296}$
& $-1.676^{+0.149}_{-0.090}$
& --
& --
\\
& \textbf{GOA}
& $-1.608^{+0.324}_{-0.269}$
& $8.209^{+0.181}_{-0.194}$
& $0.084^{+0.239}_{-0.496}$
& $0.061^{+0.148}_{-0.048}$
& --
& --
& --
& $3405^{+175}_{-171}$
& $0.581^{+0.134}_{-0.172}$
\\
\hline

JADES124327
& \textbf{SF}
& $-0.455^{+0.128}_{-0.077}$
& $9.601^{+0.116}_{-0.120}$
& $0.344^{+0.040}_{-0.070}$
& $2.316^{+0.224}_{-0.226}$
& --
& --
& --
& --
& --
\\
& \textbf{DOA}
& $-1.332^{+0.952}_{-0.463}$
& $7.812^{+0.235}_{-0.260}$
& $-0.003^{+0.292}_{-0.490}$
& $0.075^{+0.144}_{-0.056}$
& $1.677^{+0.163}_{-0.164}$
& $2.195^{+0.194}_{-0.153}$
& $-1.733^{+0.100}_{-0.049}$
& --
& --
\\
& \textbf{GOA}
& $-1.219^{+0.884}_{-0.556}$
& $7.852^{+0.329}_{-0.284}$
& $0.163^{+0.169}_{-0.431}$
& $0.107^{+0.315}_{-0.084}$
& --
& --
& --
& $4434^{+180}_{-181}$
& $0.811^{+0.191}_{-0.289}$
\\
\hline

JADES126594
& \textbf{SF}
& $0.163^{+0.020}_{-0.045}$
& $9.656^{+0.109}_{-0.100}$
& $0.394^{+0.004}_{-0.008}$
& $3.111^{+0.169}_{-0.187}$
& --
& --
& --
& --
& --
\\
& \textbf{DOA}
& $-1.446^{+0.685}_{-0.393}$
& $9.172^{+0.318}_{-0.275}$
& $0.240^{+0.100}_{-0.134}$
& $1.465^{+0.681}_{-0.502}$
& $1.196^{+0.176}_{-0.243}$
& $3.583^{+0.296}_{-0.443}$
& $-1.650^{+0.211}_{-0.109}$
& --
& --
\\
& \textbf{GOA}
& $-0.113^{+0.246}_{-0.954}$
& $8.501^{+0.206}_{-0.168}$
& $-0.401^{+0.315}_{-0.363}$
& $0.245^{+0.244}_{-0.119}$
& --
& --
& --
& $3113^{+115}_{-81}$
& $-0.078^{+0.095}_{-0.100}$
\\
\hline

JADES210600
& \textbf{SF}
& $-0.223^{+0.119}_{-0.033}$
& $9.425^{+0.118}_{-0.099}$
& $0.395^{+0.003}_{-0.007}$
& $1.593^{+0.122}_{-0.114}$
& --
& --
& --
& --
& --
\\
& \textbf{DOA}
& $-0.097^{+0.192}_{-0.304}$
& $8.802^{+0.166}_{-0.186}$
& $0.232^{+0.116}_{-0.203}$
& $0.335^{+0.315}_{-0.195}$
& $0.995^{+0.123}_{-0.169}$
& $3.218^{+0.316}_{-0.338}$
& $-1.711^{+0.145}_{-0.067}$
& --
& --
\\
& \textbf{GOA}
& $-1.189^{+0.553}_{-0.564}$
& $8.885^{+0.145}_{-0.202}$
& $-0.120^{+0.288}_{-0.401}$
& $0.145^{+0.157}_{-0.090}$
& --
& --
& --
& $3447^{+126}_{-125}$
& $-0.157^{+0.104}_{-0.114}$
\\
\hline

JADES211388
& \textbf{SF}
& $-1.883^{+0.141}_{-0.087}$
& $10.458^{+0.080}_{-0.083}$
& $0.386^{+0.007}_{-0.008}$
& $3.947^{+0.040}_{-0.083}$
& --
& --
& --
& --
& --
\\
& \textbf{DOA}
& $-1.404^{+0.140}_{-0.173}$
& $8.971^{+0.021}_{-0.043}$
& $0.022^{+0.032}_{-0.017}$
& $0.805^{+0.073}_{-0.077}$
& $1.775^{+0.070}_{-0.081}$
& $3.808^{+0.140}_{-0.244}$
& $-1.717^{+0.107}_{-0.062}$
& --
& --
\\
& \textbf{GOA}
& $-1.777^{+0.244}_{-0.161}$
& $8.815^{+0.096}_{-0.109}$
& $-0.729^{+0.267}_{-0.184}$
& $0.175^{+0.114}_{-0.049}$
& --
& --
& --
& $3114^{+146}_{-84}$
& $0.389^{+0.062}_{-0.056}$
\\
\hline
\end{tabular}
}

\end{table*}

\subsection{Star-forming host galaxy}
The star-forming model must be able to explain the rise in the rest-frame optical while simultaneously explaining the fall in the rest-frame UV with only stars and a dust attenuation screen as seen in Fig.~\ref{fig:Fitting_Results_common} constructed using the maximum a posteriori (MAP) values. 

The stellar mass in this scenario is approximately 0.3 to 1.8 dex higher as compared to DOA or GOA models. This is paired with an almost flat dust law with very high dust attenuation $A_{V,\mathrm{host}}\approx\SI{2.7}{mag}$, spanning $1.6\text{--} \SI{3.9}{mag}$. The $n_\mathrm{host}$ posterior converged to the prior limits (i.e. maximally grey). Translating to a much higher stellar mass as compared to other models. The grey attenuation law allows for more UV continuum to pass through, therefore requiring a larger mass of old stellar population to produce the optical rise as compared to GOA and DOA, driving up the mass-to-light ratio. This, combined with a substantial dust attenuation, increases the inferred stellar masses above those obtained with the AGN models.

Additionally, the model struggles to recreate the optical rise seen for JADES121003 in Fig.~\ref{fig:Fitting_Results_common}. In the SF model, the optical rise is generated with an intense burst of stars in the oldest stellar bin and the UV rise using younger stars. The stellar $V$-band magnitude mass-to-light increases with age \citep{2003MNRAS.344.1000B}, so the optical luminosities with an older stellar population can push the mass-weighted age of the source to be shifted to the older bins. In the MIRI/SMILES survey, the older and heavily attenuated population dominating the rest-frame optical accounted for more than 90\% of the inferred stellar mass \citep{Pérez-González_2024}.

\subsection{Dust Obscured AGN}
Figure~\ref{fig:Fitting_Results_common} shows the results of fitting the dust obscured AGN model described in Sect.~\ref{DOA_AGN_theory}. All DOA models result in a lower stellar mass compared to the SF models. This is because older stars are no longer required to reproduce the rise in the rest-frame optical. The rise is here caused by an AGN which is 10--100 times as bright as the stellar continuum at \SI{5500}{\angstrom}. For all the galaxies, the AGN is heavily attenuated by line-of-sight dust with a very steep dust law. The extinction power law indices are between ${-1.6}$ to ${-1.8}$, which is steeper than the SMC \citep{Gordon2024}, MW \citep{Cardelli_1989} and star-burst \citep{2000ApJ...533..682C} extinction curves. DOA models require the AGN to have an exotic, steep dust law contrary to the \citet{2025NatAs...9..458M} trend for galaxies, resulting in a negligible contribution of AGN light to the UV and little to no attenuation in the NIR. The AGN and the host galaxy light are additionally subject to host-galaxy attenuation, described by a Calzetti-like curve ($n_\mathrm{host}\sim0$) and relatively dust-free but non-zero attenuation \citep{2000ApJ...533..682C}. It should also be noted that the rest-frame UV can be recreated by an unattenuated AGN, but this solution is not preferred in the fitting. 

\subsection{Gas Obscured AGN}
Figure~\ref{fig:Fitting_Results_common} shows the results of fitting a gas obscured AGN model described in Sect.~\ref{GOA_AGN_theory}. All GOA models result in a stellar mass that is lower than that of the SF models but of the same order of magnitude as the DOA models. This is because the older stars are no longer required to reproduce the rise in the rest-frame optical in agreement with \citet{merida2026testing}. Similar to DOA, the preferred GOA models have Calzetti-like dust laws with a lower, or at most comparable, dust attenuation for the host-galaxy attenuation. The colour temperature is in the range $\sim\SI{3100}{}$--$\SI{4400}{K}$.

\section{Number densities} \label{sec:ND}
This section quantifies the abundance of NIRCam--MIRI colour-selected LRDs in the MIDIS field at $z>6$. Both the GOA and DOA fits indicate that the host galaxy dominates the rest-frame UV emission, while the AGN contributes a larger fraction of the rest-frame optical emission than the UV emission. Therefore, the abundance measurements use and compare the rest-frame luminosity functions at \SI{1500}{\angstrom} and \SI{5100}{\angstrom} over $6<z<9$. The resulting comoving number densities quantify the abundance of LRDs above each luminosity threshold and are compared with estimates from larger surveys. 

\subsection{UV luminosity function} \label{sec:ND_UV_LF}
To assess the completeness of the selection criterion, a UV luminosity function $\phi(M_\mathrm{UV})$ was constructed across $z\simeq6\text{--}9$ in three luminosity bins within one redshift interval. This function indicates whether the abundance in the single-pointing MIDIS field is comparable to that in larger NIRCam-based surveys. 

The $\phi(M_\mathrm{UV})$ estimation is a modified version of the classic $V_\mathrm{max}$ method \citep{1968ApJ...151..393S}. The modification accounts for the redshift dependence of the photometric selection criterion as presented by \citet{2026arXiv260407138R}.
This method calculates an effective volume ($V_{\mathrm{eff,}i}$) for each source $i$ by moving the source across redshift regimes and correcting for cosmological dimming and bandpass shifting. \citet{2026arXiv260407138R} compare the modified $V_{\mathrm{eff,}i}$ method to results using the $V_\mathrm{max}$ method from \citet{2024ApJ...968...38K} and find no statistical difference between the two.

At each redshift realisation, the sources are reevaluated using the adopted criteria. At each redshift reevaluation, a source function $(S_{i}(z))$ value of 1 is assigned if the source is selected and 0 otherwise. The luminosity function is then given by 
\begin{equation}
    \phi(M_\mathrm{UV})=\frac{1}{\Delta M_\mathrm{UV}}\sum_{i=1}^N\frac{1}{V_{\mathrm{eff,}i}}. \label{eq:UVLF}
\end{equation}
where the effective volume across redshift bins $z_1$ to $z_2$ of source $i$ in $\Delta M_\mathrm{UV}$ with $N$ total sources is 
\begin{equation}
    V_\mathrm{eff,i}=\int_{z_1}^{z_2} S_{i}(z) \frac{dV}{dz}dz.\label{eq:effvol}
\end{equation}

To avoid making assumptions about the LRD source population, following the works of \citet{2024ApJ...968...38K} and \citet{2026arXiv260407138R}, corrections to the global magnitude-completeness were not applied. $M_\mathrm{UV}$ was measured with Monte-Carlo resampling of the GOA posterior distributions of the source SEDs at rest-frame $\lambda=\SI{1500}{\angstrom}$. Due to the low number of sources, the uncertainty of $\phi(M_\mathrm{UV})$ includes Poisson counting errors propagated by assigning a Poisson-distributed multiplicity with an expectation of unity for every source found in the $\Delta M_\mathrm{UV}$ in every $M_\mathrm{UV}$ realisation. Table~\ref{tab:doa_goa_bh_properties} shows the resampled $M_\mathrm{UV}$ median and 68 percentile confidence interval for both GOA and DOA models for comparison. 

\begin{figure}[htb]
    \centering
    \includegraphics[width=\linewidth]{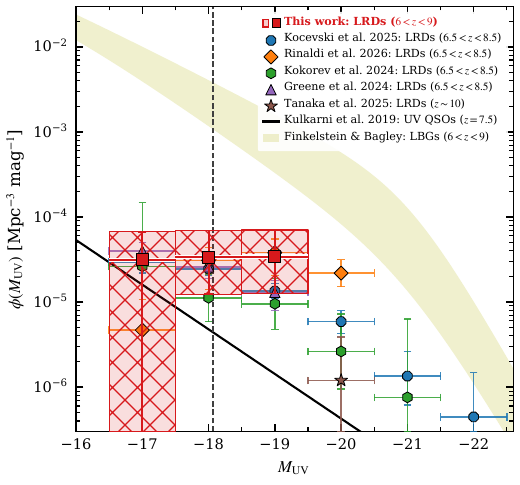}
\caption{UV luminosity function of the NIRCam--MIRI colour--selected LRDs in redshift bin $6<z<9$ binned in three $M_\mathrm{UV}$ bins centred at $\left[-17,-18,-19\right]$. The luminosity function from this study is presented in red squares, with the uncertainty region in a red hatched box. LRDs from photometrically and spectroscopically selected studies presented in \citet{2024ApJ...964...39G,2024ApJ...968...38K,2026arXiv260407138R,2025ApJ...986..126K} in a slightly narrower redshift range of $6.5<z<8.5$ are overplotted for reference. Additionally, a higher-redshift UV luminosity function detected at $8.5<z<10.5$ by \citet{2025ApJ...995...21T} is overplotted for reference. The measurements of LRDs are compared to Lyman-Break Galaxies (LBGs) in pink highlight in the redshift regime of this work as well as UV-selected QSOs at $z=7.5$ in a solid black line \citep{2022ApJ...938...25F, 2019MNRAS.488.1035K}. The black dashed vertical line marks the 5$\sigma$ detection limit of the {F150W} filter; to the left of it, the UV luminosity function becomes incomplete.
}
    \label{fig:UVLF}
\end{figure}
The UV luminosity function of the LRDs selected in the $6<z<9$ sample seen in Fig.~\ref{fig:UVLF} is relatively flat over the range $- 19.5\leq M_\mathrm{UV}\leq\SI{-16.5}{mag}$, with a luminosity density of $\phi(M_\mathrm{UV})\approx\SI{3.3e-5}{Mpc^{-3}mag^{-1}}$ across the three luminosity bins. The measured number densities vary only slightly across the three luminosity bins, but the differences are small compared to their uncertainties, as shown in Table~\ref{tab:UVLF}. 

The measured luminosity function is broadly consistent with previous measurements of LRDs in the literature \citep{2025ApJ...986..126K, 2024ApJ...968...38K, 2024ApJ...964...39G, 2026arXiv260407138R}, despite differences in selection criteria and redshift range. 
The measured LRD number densities exceed the $z=7.5$ UV-selected QSO luminosity function of \citet{2019MNRAS.488.1035K}, by approximately $0.4$ dex at $M_\mathrm{UV}=\SI{-17}{mag}$ to $1.5$ dex at $M_\mathrm{UV}=\SI{-19}{mag}$. The luminosity function of LRDs is significantly lower than that of the high-redshift Lyman-Break Galaxies (LBGs) \citep{2022ApJ...938...25F}, lying approximately $0.9$--$2$ dex below the lower 
boundary of the $6<z<9$ LBG range over the luminosity range probed. The offset implies an occupation fraction of $\sim 1.9$--$7.9\%$ for the LRDs as compared to LBGs. 

\begin{table}[hbt]
\centering
\caption{Binned UV luminosity function of the LRDs between $6<z<9$. The first column represents the rest-frame UV absolute magnitude in AB mag, the second column is the luminosity function for the $M_\mathrm{UV}$ bin in \SI{}{Mpc^{-3}mag^{-1}}, and finally the last column represents the number of LRDs in the particular $M_\mathrm{UV}$ bin. Uncertainties correspond to the 16th and 84th percentiles.}
\label{tab:UVLF}

\renewcommand{\arraystretch}{1.4} 
\setlength{\tabcolsep}{10pt}      

\begin{tabular}{ccc}
\hline\hline
$M_{\mathrm{UV}}$
& $\phi\left(M_\mathrm{UV}\right)$ $\left[\times 10^{-5} \right]$
& Number of LRDs \\
\hline
$-19.0$ & $3.42^{+3.58}_{-2.16}$ &2\\
$-18.0$ & $3.37^{+3.57}_{-2.13}$ &2\\
$-17.0$ & $3.13^{+3.57}_{-3.13}$ &2\\
\hline
\end{tabular}
\end{table}

\subsection{UV number density}\label{sec:ND_UV_ND}

\begin{figure*}[hbt]
    \centering
    \includegraphics[width=\linewidth]{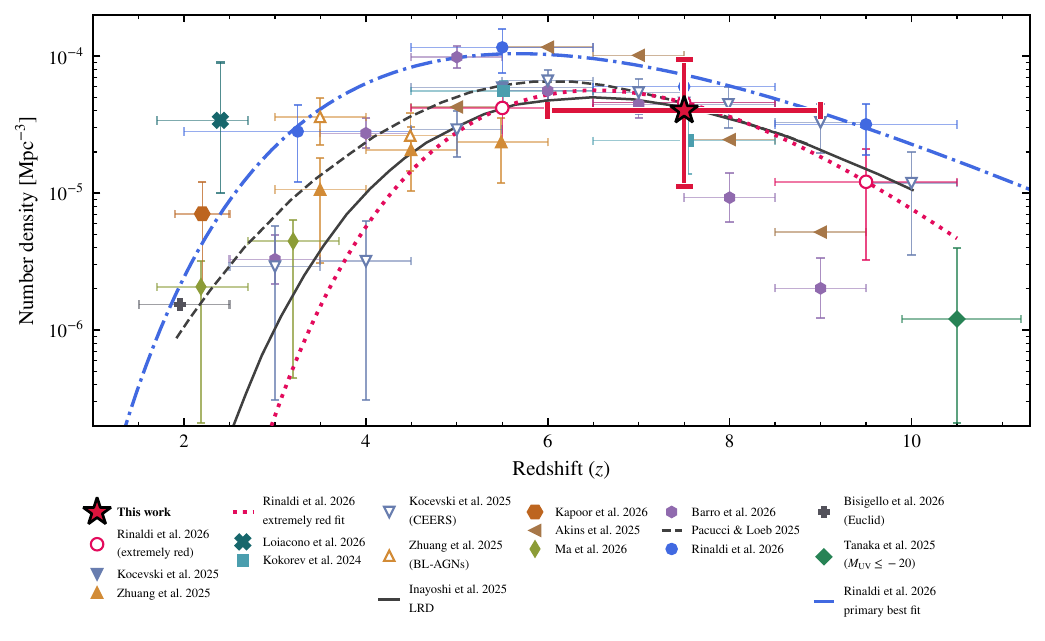}
    \caption{Redshift evolution of the number density of the NIRCam--MIRI photometrically selected LRDs. This work is shown in a red star with the associated uncertainty over the $6<z<9$ range, integrated down to $M_\mathrm{UV}=\SI{-18.5}{mag}$ for comparison to the literature. The reported uncertainties include the bootstrapped SED posterior distribution as well as Poisson uncertainty and cosmic variance. The observed literature values \citep{Akins2025,2024ApJ...968...38K,2026A&A...711A..24E,2025ApJ...986..126K,2025ApJ...995...21T,barro2026comprehensive,2025arXiv250520393Z,Ma2025,Kapoor2026,Loiacono2026} are plotted alongside theoretical predictions \citep{2025ApJ...988L..22I,2025ApJ...989L..19P} and \citet{2026arXiv260407138R} best fit. Uncertainties are included when available.}
    \label{fig:LD_z}
\end{figure*}

Using the same redshift binning as Fig.~\ref{fig:UVLF}, $6<z<9$, and integrating down to $M_\mathrm{UV}=\SI{-18.5}{mag}$, two LRDs occupy a comoving volume of \SI{4.98e4}{Mpc^3}. The number density is then measured to be $4.02_{-2.90}^{+5.45}\times10^{-5}\,\mathrm{Mpc}^{-3}$ centred at $z=7.5$. The uncertainty includes Poisson counting errors and cosmic variance of $32.2\%$, following \citet{Bhowmick_2020}. For a two-object bin, the central Poisson interval on the expected number count is $-65\%$ and $+132\%$. 

The measured density, shown in Fig.~\ref{fig:LD_z}, is in agreement with theoretically predicted density profiles at $z=7.5$ from \citet{2025ApJ...988L..22I} and \citet{2025ApJ...989L..19P}. Previously observed values from \citet{2024ApJ...968...38K} are within 1.5 standard deviations. The best-fit number density distribution obtained from NIRCam-only selection of \citet{2026arXiv260407138R} is within one standard deviation of the measured value. Although Fig.~\ref{fig:LD_z} shows that the number of LRDs in this field follows the number density evolution found by NIRCam-only selection, the large uncertainty does not rule out a flattening of the LRD number density, as this measurement spans a larger redshift bin. The number density of extremely red colour of \SI{1.5}{mag} from \citet{2026arXiv260407138R} is plotted alongside the less red \SI{0.5}{mag} in Fig.~\ref{fig:LD_z}, highlighting the underestimation in LRD selection. A larger survey area is required to confirm if the density is flattening, as large counting errors currently dominate the uncertainty.

\subsection{Optical luminosity function}
The interpretation of the LRD UV luminosity function depends on the origin of the rest-frame UV continuum. In the GOA and DOA fits, the host galaxy dominates the rest-frame UV. In this interpretation, the UV luminosity function traces the abundance of LRDs as a function of host-galaxy UV luminosity; therefore, UV luminosity cuts may exclude faint hosts that could have strong rest-frame optical hosts. This finding agrees with \citet{Leung_2025}, where the dust obscured AGN model (hybrid) also has the host galaxy dominating the rest-frame UV.

\label{sec:optical_LF}
 \begin{figure}[h!t]
    \centering
    \includegraphics[width=\linewidth]{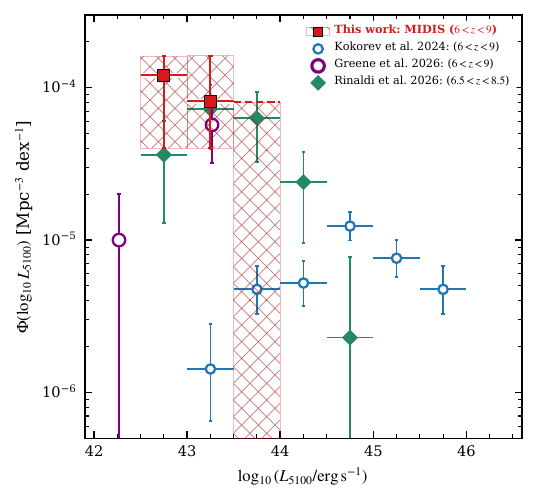}
    \caption{Optical luminosity function of the NIRCam--MIRI colour-selected LRDs in redshift bin $6<z<9$ binned in $\log_{10}{L_{5100}}=\left[42.75,43.25,43.75\right]$. The luminosity function from this study is presented in red squares, with the uncertainty region in a red hatched box. LRDs from photometrically selected studies presented in \citet{Greene_2026_k,2026arXiv260407138R,2024ApJ...968...38K} in the respective redshift ranges within $6<z<9$ are overplotted for reference. An upper limit is indicated by the bin with a dashed red line centred at $\log_{10}{L_{5100}}=43.75$.}
    \label{fig:opt_lf}
\end{figure}
The origin of the rest-frame UV continuum remains uncertain \citep[see][]{2024ApJ...968...38K, Pérez-González_2024}. In both AGN models considered here, the predominant rest-frame UV emission originates from the unobscured host galaxy. \citet{2026arXiv260407138R} found that, at a fixed $M_\text{UV}$, LRDs span a wide range of rest-frame optical slopes and luminosity $L_{5100}$ at \SI{5100}{\angstrom}. This implies that $M_\text{UV}$ mixes various subtypes and spans a broad range of sources with varying AGN contributions. This motivates measuring a complementary luminosity function at rest-frame optical, where AGN contribution is stronger in both AGN models considered here \citep[see][]{Greene_2026_k}. \citet{2026arXiv260407138R} further show that $L_{5100}$ is tightly correlated with $\beta_\text{opt}$, suggesting that $\beta_\text{opt}$ better traces the central engine that powers LRDs. Within the direct-collapse black hole scenario, gas inflows toward the central region may facilitate the formation of a massive black hole seed. After its formation, the black hole's subsequent growth and the assembly of the stellar component do not necessarily occur simultaneously \citep{merida2026testing}.

A rest-frame optical luminosity function $\Phi\left(\log_{10}{L_{5100}}\right)$ is constructed using the method described in Sect.~\ref{sec:ND_UV_LF}. Since cosmic variance is not well studied at the redshifts considered, it is not included when calculating the uncertainty of each luminosity bin. Therefore, caution is advised when interpreting the uncertainty in each luminosity bin. Additionally, a caveat is the lack of existing constraints on $L_{5100}$ due to limited exploration of this parameter in the literature at these redshifts.

The rest-frame optical luminosity function measured in three bins of width $0.5$ is presented in Fig.~\ref{fig:opt_lf} and Table~\ref{tab:opt_LF}. The luminosity function of the LRD sample is tentatively measured to fall within the range $42.50\leq \log_{10}{L_{5100}} \leq 43.5$, with an average value of \SI{1.01e-4}{Mpc^{-3} dex^{-1}}. However, the large uncertainties due to the limited number of LRDs make this claim uncertain. The third bin centred at $\log_{10}{L_{5100}}=43.75$ is an upper limit estimated to be $\SI{8.03e-5}{Mpc^{-3} dex^{-1}}$. 

The results are compared to \citet{2024ApJ...968...38K}, \citet{2026arXiv260407138R}, and \citet{Greene_2026_k} using $k_\mathrm{bol}=5.1$. The values from Table~\ref{tab:opt_LF} are consistent in the central bin with \citet{Greene_2026_k} and \citet{2026arXiv260407138R}. The dimmest bin centred at $\log_{10}{L_{5100}}=42.75$ shows a tentatively higher density than \citet{2026arXiv260407138R}; however, the large uncertainties make this statement weak. The upper limit in the brightest bin is consistent with \citet{2026arXiv260407138R} and \citet{2024ApJ...968...38K}. The large difference between the two literature values in this bin is due to the greater depth for NIRCam-selected LRDs in \citet{2026arXiv260407138R} than in \citet{2024ApJ...968...38K}. This shows that the luminosity density of LRDs is recovered with the presented NIRCam--MIRI selection, with a tentatively increased density of LRDs in the dimmest luminosity bin.

\begin{table}[hbt]
\centering
\caption{Binned rest-frame optical luminosity function of the LRDs between $6<z<9$. The first column represents the logged rest-frame optical luminosity measured at $\SI{5100}{\angstrom}$; the second column is the luminosity function for the $\log_{10}{L_{5100}}$ bin in \SI{}{Mpc^{-3}dex^{-1}}. Uncertainties correspond to the 16th and 84th percentiles. The final bin corresponds to an upper limit indicated by an arrow.}

\label{tab:opt_LF}

\renewcommand{\arraystretch}{1.4} 
\setlength{\tabcolsep}{10pt}      

\begin{tabular}{cc}
\hline\hline

$\log_{10}{\left(L_{5100}/\SI{}{erg^{}s^{-1}}\right)}$ & $\Phi\left(\log_{10}{L_{5100}}\right)$ \\
\hline
$42.75$ & $1.21^{+0.40}_{-0.80}\times10^{-4}$ \\
$43.25$ & $8.15^{+8.09}_{-4.13}\times10^{-5}$ \\
$43.75$ & $0.00^{\rightarrow 8.03}_{0.00}\times10^{-5}$ \\
\hline
\end{tabular}
\end{table}

\subsection{Optical number density}
\begin{figure}[hb]
    \centering
    \includegraphics[width=1\linewidth]{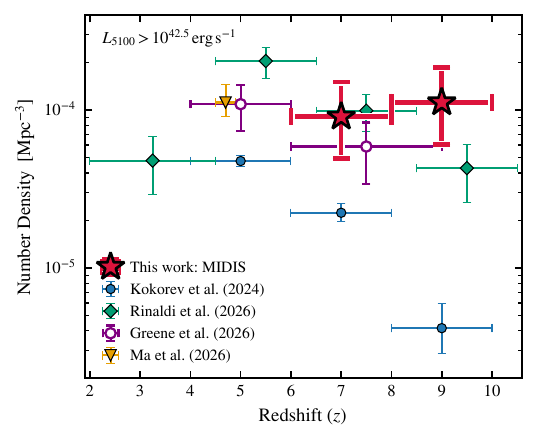}
    \caption{Redshift evolution of the number density of the NIRCam--MIRI photometrically selected LRDs. This work is shown in a red star with
    the associated uncertainty over the $6\leq z < 8$ and $8\leq z < 10$ ranges, integrated down to $\log_{10}{L_{5100}} = 42.50$ for comparison to the literature. The literature values with number density presented with a rest-frame luminosity function, integrating down to $\log_{10}{L_{5100}}\geq42.50$, are overplotted \citep{2024ApJ...968...38K,2026arXiv260407138R, Greene_2026_k, Ma2025}.}
    \label{fig:opt_ld}
\end{figure}
Figure~\ref{fig:opt_ld} illustrates the number density redshift evolution integrated from $\log_{10}{L_{5100}}\geq42.50$. The optical number density was constructed in two redshift bins using the method described in Sect.~\ref{sec:ND_UV_ND} for the optical. This integration limit recovers all six LRDs. This shows that calculating the number density with the optical $\SI{5100}{\angstrom}$ recovers six LRDs, compared with two in a similar exercise for $M_\mathrm{UV}\leq -18.5$. 

The results show that the number density between bins centred at $z=7$ and $z=9$ shows little to no evolution within the reported uncertainties. Several NIRCam-selected LRDs show a declining trend above $z\sim6$ \citep{2024ApJ...968...38K,2026arXiv260407138R, Greene_2026_k}. As source redshift increases, NIRCam progressively samples bluer rest-frame wavelengths. This shortens the baseline to measure the rise in rest-frame optical wavelength, as suggested by \citet{weibel}. Deep MIDIS/MIDIS-Red imaging extends the baseline and improves sensitivity to sources with lower rest-frame optical slopes. Constraining redshift evolution of sources beyond $z>6$ using NIRCam will be subject to incompleteness.

\section{Black hole properties}\label{BH-hostMass}
This section compares the black hole masses inferred from the GOA and DOA models for the six MIDIS LRDs and places these results within the context of local and high-redshift black hole–stellar mass relations. Additionally, the GOA fits provide effective blackbody radii for the gas cocoons, which are compared with reverberation-mapped broad-line region radii at similar $L_{5100}$.
\begin{table*}[t]
\caption{SED resampled posterior medians with 16th--84th-percentile credible interval for rest-frame $\SI{1500}{\angstrom}$ UV magnitudes, rest-frame $\SI{5100}{\angstrom}$ luminosities, black hole masses, and black hole-to-stellar mass ratios inferred from the DOA and GOA models.}
\label{tab:doa_goa_bh_properties}
\centering
\renewcommand{\arraystretch}{1.25}
\resizebox{\textwidth}{!}{%
\begin{tabular}{lcccccccc}
\toprule
 & \multicolumn{4}{c}{DOA} & \multicolumn{4}{c}{GOA} \\
\cmidrule(lr){2-5}\cmidrule(lr){6-9}
ID & $M_{\rm UV}$ & $\log_{10}{ \left(L_{5100}/\SI{}{erg s^{-1}}\right)}$ & $\log_{10}(M_{\rm BH}/M_\odot)$ & $M_{\rm BH}/M_\star$ & $M_{\rm UV}$ & $\log_{10}{ \left(L_{5100}/\SI{}{erg s^{-1}}\right)}$ & $\log_{10}(M_{\rm BH}/M_\odot)$ & $M_{\rm BH}/M_\star$\\
 & [mag] &  & & & [\SI{}{mag}] &  & & \\
\midrule
JADES116720 & $-17.12_{-0.08}^{+0.10}$ & $42.94_{-0.03}^{+0.03}$ & $6.96_{-0.11}^{+0.13}$ & $5.77_{-1.98}^{+3.52}$ & $-16.80_{-0.26}^{+0.14}$ & $42.87_{-0.02}^{+0.04}$ & $5.36_{-3.04}^{+0.24}$ & $0.0133_{-0.0133}^{+0.1002}$ \\
JADES121003 & $-17.77_{-0.07}^{+0.07}$ & $43.00_{-0.03}^{+0.03}$ & $7.10_{-0.11}^{+0.12}$ & $11.11_{-3.55}^{+6.57}$ & $-17.75_{-0.07}^{+0.07}$ & $42.98_{-0.04}^{+0.03}$ & $5.52_{-0.09}^{+0.07}$ & $0.285_{-0.100}^{+0.152}$ \\
JADES124327 & $-16.81_{-0.11}^{+0.13}$ & $42.88_{-0.02}^{+0.01}$ & $6.47_{-0.05}^{+0.06}$ & $6.32_{-2.54}^{+5.03}$ & $-16.72_{-0.13}^{+0.17}$ & $42.88_{-0.02}^{+0.01}$ & $5.11_{-0.04}^{+0.05}$ & $0.254_{-0.128}^{+0.227}$ \\
JADES126594 & $-18.14_{-0.05}^{+0.07}$ & $43.10_{-0.01}^{+0.01}$ & $7.40_{-0.12}^{+0.14}$ & $2.16_{-0.94}^{+1.60}$ & $-18.09_{-0.06}^{+0.06}$ & $43.09_{-0.01}^{+0.01}$ & $5.57_{-0.04}^{+0.05}$ & $0.151_{-0.050}^{+0.066}$ \\
JADES210600 & $-19.12_{-0.03}^{+0.03}$ & $43.27_{-0.01}^{+0.01}$ & $6.93_{-0.06}^{+0.06}$ & $1.81_{-0.62}^{+1.02}$ & $-19.08_{-0.04}^{+0.04}$ & $43.27_{-0.01}^{+0.01}$ & $5.47_{-0.04}^{+0.03}$ & $0.0524_{-0.0136}^{+0.0263}$ \\
JADES211388 & $-19.06_{-0.03}^{+0.03}$ & $43.50_{-0.01}^{+0.01}$ & $7.92_{-0.08}^{+0.07}$ & $11.11_{-1.96}^{+1.86}$ & $-19.03_{-0.03}^{+0.03}$ & $43.51_{-0.02}^{+0.01}$ & $6.18_{-0.07}^{+0.06}$ & $0.293_{-0.050}^{+0.073}$ \\
\bottomrule
\end{tabular}%
}
\end{table*}

\subsection{Masses}
The black hole mass is calculated differently for the DOA and GOA models. 
\begin{figure}[hb!]
    \centering
    \includegraphics[width=\linewidth]{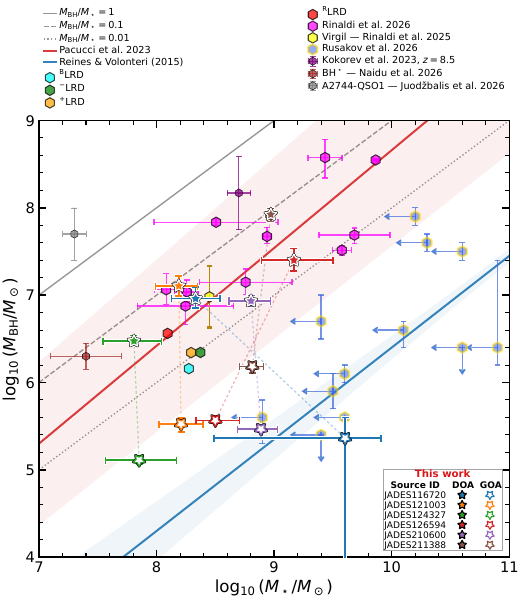}
    \caption{
    Black hole mass ($M_{\mathrm{BH}}$) as a function of stellar mass
    ($M_\star$) for the selected LRDs. The GOA results are represented by
    downward-pointing stars, while the DOA results are represented by
    upward-pointing stars. The red line represents the $z>4$ black hole--stellar mass
    relation proposed by \citet{2023ApJ...957L...3P}, while the local relation is
    taken from \citet{2015ApJ...813...82R}. The black hole mass estimates
    associated with the four \citet{2026arXiv260220247P} templates,
    ${}^{\mathrm{R}}\mathrm{LRD}$, ${}^{+}\mathrm{LRD}$,
    ${}^{-}\mathrm{LRD}$, and ${}^{\mathrm{B}}\mathrm{LRD}$,
    are shown as cyan, blue, orange, and red hexagons, respectively.
    Pink hexagons show the LRDs reported by
    \citet{2026arXiv260407138R}, while semi-transparent hexagons indicate
    the corresponding black hole masses corrected for electron scattering
    by \citet{2026Natur.649..574R}. The yellow hexagon denotes VIRGIL
    \citep{Rinaldi_2025}. The grey plus denotes A2744-QSO1
    \citep{2026MNRAS.546ag086J}; the orange marker denotes the black hole star
    ($\mathrm{BH}^{\ast}$) candidate presented by \citet{Naidu2026}, and
    the purple plus represents the high-redshift broad-line AGN reported
    by \citet{2023ApJ...957L...7K}. Arrows on uncertainty indicate limits.
    }
    \label{fig:bhmass}
\end{figure}
For a given Eddington ratio $\lambda_{\mathrm{Edd}}$ and the bolometric luminosity $L_{\mathrm{bol}}$ the black hole mass, as described in \citet{shen2013massquasars}, is given by
\begin{equation}
M_{\mathrm{BH}}
=
\frac{\sigma_{\mathrm{T}}\,L_{\mathrm{bol}}}
{4\pi G\,m_{\mathrm{p}}\,c\,\lambda_{\mathrm{Edd}}},
\label{eq:black_hole_mass}
\end{equation}
where $G$ is the gravitational constant, $m_\mathrm{p}$ is the mass of the proton, $c$ is the speed of light, and $\sigma_\mathrm{T}$ is the Thomson scattering cross section. This equation follows from balancing a spherically symmetric inward gravitational force on an ionised gas with an equally symmetric outward radiation pressure exerted through Thomson scattering with isotropic emission \citep{Frank2002, Condon2016}.
Motivated by recent spectroscopic inference of Eddington ratios of order unity for compact broad-line LRDs \citep{Sneppen_cacooon_sirrroco,deugenio2025blackthunder} together with the fact that the lack of X-rays can be explained with such Eddington ratios in high-redshift AGNs \citep{Lambrides2026supereddington}, $\lambda_{\mathrm{Edd}}=1$ is set for the DOA model. The DOA bolometric luminosity is calculated using the bolometric correction factor $k_{\rm bol}=5.1$ applied to the intrinsic AGN luminosity at $L_{5100}$ \citep{Greene_2026_k}.

For the GOA model, once again, due to the lack of emission lines in the fitted model originating from the nuclear region and the lack of deep, high-resolution spectra, a virial black hole mass cannot be measured. The bolometric luminosity is measured by integrating the reprocessed AGN emission assuming $L_\mathrm{bol}=L_\mathrm{BB}$. 

Across the six LRDs, the GOA model yields black hole mass estimates of $\log_{10}(M_\mathrm{BH}/M_\odot)\simeq 5.1\text{--}6.2$, whereas the DOA model yields systematically higher estimates of $\log_{10}(M_\mathrm{BH}/M_\odot)\simeq 6.5\text{--}7.9$. Using the stellar masses from the posterior distribution of each fit, as shown in Table~\ref{tab:posterior_all_models} and Table~\ref{tab:doa_goa_bh_properties},  a black hole--stellar mass relation is constructed, shown in Fig.~\ref{fig:bhmass}. In the DOA model, the upward-pointing filled star gives a mass that follows the \citet{2023ApJ...957L...3P} $z>4$ AGN-stellar mass relation closely within one sigma. The GOA model black hole masses, except for JADES210600 and JADES116720, fall well outside the \citet{2023ApJ...957L...3P} scatter, and marginally within the low-redshift \citet{2015ApJ...813...82R} scatter. 

For individual LRDs, the DOA estimates exceed the corresponding GOA estimates by approximately 1--2 dex. This offset is comparable in magnitude to the scatter reported by \citet{2026Natur.649..574R} when electron scattering is included \citep{2026arXiv260322277S}. The GOA masses agree with estimates made by \citet{weibel} assuming a ${\rm BH}^{*}$ model while the DOA masses are in agreement with the dusty framework suggested by \citet{2026A&A...714A.276M}. Electron scattering broadens the line emission, artificially increasing the FWHM of the broad-line component and leading to larger black hole masses. The UV continuum of the LRD is dominated primarily by the young stellar population formed in the $<\SI{100}{Myr}$ bin; together with the fact that the GOA and DOA primarily affect the rest-frame optical continuum,  stellar masses do not change in either situation, as seen in Fig.~\ref{fig:bhmass}. JADES116720 shows large uncertainty in stellar mass in the GOA model but remains consistent with a similar stellar mass to that in the corresponding DOA model. This large uncertainty is due to bimodality in the posterior distribution.

Figure~\ref{fig:bhmass} shows DOA masses following the high-redshift black hole--stellar mass relation \citep{Pacucci_2024,2023ApJ...957L...3P}, with masses two to three dex above those of massive black holes on the local relation. In contrast, the GOA model masses fall below or between the higher- and lower-redshift black hole--stellar mass relations \citep{2015ApJ...813...82R}. If the measured LRD Balmer widths are broadened by scattering rather than kinetic motion, this will systematically overestimate masses by 1--\SI{2}{dex} \citep{2026Natur.649..574R, Naidu2026}. 

However, the accuracy of the measurements needs to be fully assessed by comparing LRDs with high-resolution NIRSpec Grating spectra and photometry and evaluating differences in mass estimates between the two methods. Regardless, the agreement in both offset and scatter supports the GOA as a physically meaningful descriptive model of the central engine. Integrating a photometrically fitted blackbody gives $L_\mathrm{bol}$ without spectroscopy, bolometric corrections, or virial assumptions \citep{Greene_2026_k}. 

A useful test of the GOA model's validity would be to apply it to synthetic photometry of LRDs generated from spectra of LRDs for which independent, electron-scattering-corrected single-epoch virial black hole mass estimates are available \citep{2026Natur.649..574R}. The GOA model masses can be directly compared with virial estimates, quantifying any systematic biases (e.g., underestimating IR emission or incomplete gas reprocessing) from using a pure blackbody model. A similar comparison can be made to modified-blackbody models of the red optical continuum for completeness \citep[e.g.][]{hviding2026xraydotexoticdust,degraaff2026littlereddotshost,lin2026lrds2lowredshiftlittlered,yanagisawa2026atlasiscalingrelation}. 
\subsection{Cocoon Radius}
\label{sec:GCR}

If the dense gas surrounding the AGN is spherically symmetric and emitting like a blackbody (optically thick), the radius of the region can be derived from the Stefan--Boltzmann law:

\begin{equation}
R_{\mathrm{BB}}
=
D_L
\left[
\frac{f_{\nu_0,\mathrm{bb}}}
{\pi(1+z)B_{\nu_0}(T_{\mathrm{BB}})}
\right]^{1/2}.
\label{eq:blackbody_radius}
\end{equation}
Here, $D_L$ is the luminosity distance, and $f_{\nu_0,\mathrm{bb}}$ is the unattenuated blackbody flux density evaluated at the normalisation frequency $\nu_0=c/\lambda_0$, where $\lambda_0=\SI{5500}{\angstrom}$. The full derivation is found in Appendix~\ref{app:blackbody_radius}.
\begin{figure}[hb!]
    \centering
    \includegraphics[width=\linewidth]{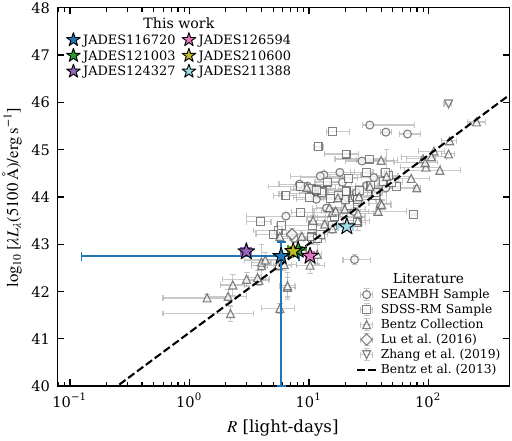}
    \caption{BLR radius vs continuum luminosity at $\SI{5100}{\angstrom}$. Coloured stars represent the radii, and luminosity is obtained by assuming the GOA model is a perfect blackbody, using Eq.~\eqref{eq:blackbody_radius} for each unique coloured source. Grey open symbols show literature measurements of the \ce{H\beta} reverberation-mapped BLR radii of low-redshift AGN. The circles represent the SEAMBH sample \citep{2015ApJ...806...22D,2016ApJ...825..126D,2018ApJ...856....6D}, squares the SDSS-RM sample \citep{2017ApJ...851...21G}, and upward-pointing triangles the Bentz collection compiled by \citet{2019ApJ...883..170M}. The diamond and downward-pointing triangle show individual sources of NGC5548 \citep{2016ApJ...827..118L} and 3C273 \citep{2019ApJ...876...49Z}. Error bars indicate the associated one-sigma uncertainties. The black dashed line shows the best fit to \citet{2013ApJ...767..149B}. 
}
    \label{fig:LR}
\end{figure}

Assuming the gas cocoon is spherical and a single-temperature emitter, Eq.~\eqref{eq:blackbody_radius} gives the effective blackbody radius of the region. For a fixed temperature and luminosity, the gas cocoon has a maximum thermal surface brightness. Introducing an effective emissivity $0<\epsilon_{\mathrm{eff}}\leq1$, such that
$L=4\pi R^2\epsilon_{\mathrm{eff}}\sigma_{\mathrm{SB}}T^4$, gives $R=R_{\mathrm{BB}}\epsilon_{\mathrm{eff}}^{-1/2}$, and the radius inferred using Eq.~\eqref{eq:blackbody_radius} is thus a lower limit.

The radii for the six sources are calculated using the fitted values of $\log_{10}{f_\mathrm{bb}}$ and $T_\mathrm{BB}$ for the GOA model. The radii span 3.0--20.6 light-days, as seen in Fig.~\ref{fig:LR}. The figure also shows the characteristic scales of reverberation-mapped BLRs in low-luminosity AGNs \citep{2013ApJ...767..149B}. 

\citet{2026Natur.649..574R} electron scattering permits sizes of a few light-days for electron densities $n_{\mathrm{e}}\gtrsim10^8\,\mathrm{cm}^{-3}$, with larger sizes allowed at lower densities. \citet{Sneppen_cacooon_sirrroco} show that the line-forming region occurs in the gas cocoon, which is on the same response scale as the line-emitting gas of low-luminosity AGN, which spans the same light-days as Eq.~\eqref{eq:blackbody_radius} provides.

\section{Discussion}\label{sec:Discussion}
This section discusses the effectiveness of MIDIS photometry in distinguishing gas-reprocessed emission from a dust-reddened accretion disc as the source of the rest-frame optical rise. Then the abundance of LRDs relative to Lyman-break galaxies is used to estimate the cumulative duration of the observable LRD phase and to assess the potential extent of black hole growth during this period.

\subsection{Degeneracy}
The pure SF model is disfavoured relative to the best-fitting AGN model ($\Delta\mathrm{BIC}>9$) across all six MIDIS LRDs. The best fit requires a dust curve that pushes to the edge of the prior, with a grey dust index. For JADES121003, the DOA and GOA models infer identical rest-frame optical luminosities of $\log_{10}{(L_{\SI{5100}{}}/\SI{}{erg\,s^-1})}=43.00\text{ and }42.98$, respectively. Although the BIC difference is only $0.63$, the median black hole masses differ by 1.5 orders of magnitude. At $z_\mathrm{phot}=8.34$, the F1000W probes a rest-frame $\SI{1.07}{\mu m}$. With a blackbody colour temperature of $T_\mathrm{BB}=\SI{3405}{K}$, the F1000W cannot probe the peak of the flux at $\SI{1.50}{\mu m}$. F1000W instead traces the rising rest-frame optical continuum. In addition, this source has the bluest rest-frame optical continuum as seen in Table~\ref{tab:lrd_template_chi2} and Fig.~\ref{fig:lrd_template_comparison}, making it easier for a dust-reddened optical AGN accretion disc to reproduce similar shapes. For JADES116720, the DOA and GOA models have statistically indistinguishable goodness of fit. \citet{2026Iani} found a pattern of degeneracy in Abell2744-QSO1 at $z=7.04$. Although F770W and F1000W constrained a turnover near rest-frame $\SI{1}{\micro\metre}$, both dust reddening and gas reprocessing remained possible explanations for its red continuum. To break the degeneracy, deep F1800W photometry is suggested to constrain the nature of the two MIDIS sources. Of the remaining four LRDs, three show strong evidence for the GOA model while JADES124327 has a weaker preference for GOA.

\subsection{Origin of the optical rise}
The GOA model temperatures of $T_{\mathrm{BB}}\simeq\SI{3100}{}\text{--}\SI{4400}{K}$ place the blackbody in the rest-frame optical redward of the Balmer break. JADES126594 and JADES211388, which have the strongest evidence for the GOA model, only have posterior medians lying $\approx\SI{110}{K}$ above the lower bound of the temperature prior. The GOA model fitting does not intrinsically produce a Balmer break. Under LTE, the predicted colour temperatures are too low to produce a statistically significant population of hydrogen at the $n=2$ level and thus a Balmer break \citep{Liu_2025}. However, modelling has shown that super-Eddington accretion surrounding LRDs at photospheric effective temperatures of $\sim\SI{4000}{K}$ and densities $<\SI{e-9}{g\,cm^{-3}}$ can produce Balmer breaks and act as photospheric atmospheres \citep{Liu_2025}. These atmospheres produce a red continuum while also self-absorbing to produce a Balmer break. These radiative processes are not modelled in the GOA model due to the added complexity and should ideally be addressed with high-resolution spectra. It is further observed that the LRD template best matches none of the six LRDs with the strongest Balmer break; therefore, the physics from the change in opacity across the limit would not have added any significant information. 

If the optical rise in the fits is truly thermal, the temperatures are too high for emission from conventional dust grains, because they would sublimate before reaching temperatures higher than \SI{1200}{}--\SI{2000}{K} \citep{_sublimation,2011EP&S...63.1067K, Baskin_2017}. This constraint, however, does not disfavour the DOA model, because the dust can act as an attenuating medium outside the sublimation radius rather than as the source of the optical rise \citep{1993ApJ...402..441L}.

The DOA model reproduces the same optical rise behind $A_\mathrm{V, AGN}\approx3$ dust, with emission higher than the host galaxy continuum at $\SI{5500}{\angstrom}$. Radiation pressure at high Eddington ratios is expected to quickly reduce the covering factors of dust obscuring AGN \citep{2008MNRAS.385L..43F}, as in \citet{2026A&A...714A.276M}.

This is not always guaranteed, as rapidly accreting luminous AGN can be persistently obscured due to a variety of factors, such as the clumpy nature of dust distributed on dust-torus scales or continuously replenishing nuclear inflow material \citep{Jun_2021}. The frequent detection of broad lines in the LRDs favours geometries which permit leakage from the central regions of the AGN, such as a low geometrical covering factor and a clumpy medium \citep{2024ApJ...964...39G}. 

The $A_{\rm V, AGN}\approx\SI{3}{mag}$ seen in the DOA model will allow for broad lines to shine through, although for \ce{H\alpha} it will be approximately $11\%$ for $n_{\mathrm{AGN}}=0$, $13\%$ for $n_{\mathrm{AGN}}=-0.5$, and $19\%$ for the fitted dust index $n_{\mathrm{AGN}}\simeq-1.7$. Such high values are seen in the BLRs of nearby Seyfert AGNs, reaching as high as \SI{6}{mag} in some cases \citep{2016MNRAS.462.3570S}. Spectroscopic fitting of dust attenuated AGN models also show a $A_{\rm V,AGN}\sim\SI{3}{mag}$ at both $z=7.04$ \citep{Furtak_2024} and $z=3.10$ \citep{wang2025}. These dust attenuation values are similar to those adopted by \citet{2026A&A...714A.276M}. Therefore, a photometric fit that produces such values is not entirely unreasonable. 

At $z>6$, five of the six LRDs found in MIDIS have F1000W measurements probing rest-frame wavelengths from $1.05$--$\SI{1.36}{\micro\metre}$. For JADES211388, the reddest filter available is F560W probing \SI{0.6}{\micro\metre}. These rest-frame wavelengths are insufficient to see the infrared dust emission diversity
reported in \citet{Catone2026}. Accounting for this diversity in either the DOA or GOA model would require a parameter that varies both the dust temperature and the strength of the hot-dust emission. As in \citet{2026Iani}, MIDIS photometry cannot constrain these quantities independently and requires redder MIRI filter measurements.

\subsection{Timescales}

The GOA and DOA models assign rest-frame UV continuum to stellar emission from the host galaxy with stellar masses ranging from $\log_{10}{M_\star/M_\odot}\sim 7.8\text{--}9.6$. If LBGs of the same $M_\mathrm{UV}$ make up the parent population which undergoes an LRD episode in the \SI{390}{Myr} corresponding to the redshift range $6<z<9$, using the \citet{2001ApJ...547...12M} methodology, the inferred fraction of $1.9$--$7.9\%$ implies a cumulative lifetime of approximately 7.4–\SI{30.8}{Myr} spent in the observed LRD accretion state. This cumulative time could be from either a continuous phase or several shorter episodes. This is consistent with the $\sim \SI{10}{Myr}$ lifetime estimated by \citet{2026OJAp....962505S}, as well as the $\sim\SI{30}{Myr}$ lifetimes estimated by \citet{2025MNRAS.544.3407K} from LBG--LRD relative populations. 

If not every LBG enters this accretion phase to produce an LRD, then the duration a qualifying host spends in this phase should exceed the inverse of the fraction that does so to reproduce this relative abundance. Therefore, the predicted accretion phase timescales should be treated as a lower limit.
If LRDs are a transient phase of gas obscured black hole growth sustained by inflowing gas from their host galaxies, the occupation fraction of LRDs can be used to estimate the LRD phase duration \citep{2001ApJ...547...12M,2025MNRAS.544.3407K,2026OJAp....962505S}.

The GOA model's BLR radii shown in Fig.~\ref{fig:LR} set the characteristic timescale for gas to traverse the BLR. For a gas parcel moving at radial speed $v_R$, the crossing time is $t_\mathrm{cross}=R_\mathrm{BB}/v_R$. Adopting radii of {5}--\SI{30}{\text{light{-}days}} and typical LRD outflow speeds of $v_R={100}$--$\SI{400}{km s^{-1}}$ \citep{Davis_2026,Yanagisawa_2026,Matthee_2026} yields crossing times of $t_\mathrm{cross}\simeq{10}$--$\SI{250}{yr}$. For an outflow-supported gas cocoon to persist for Myr, the inflow must replenish the gas at a rate that balances the net mass loss. \citet{2025MNRAS.544.3407K} showed that interstellar gas supplied by the host at ${\sim}1\, M_\odot\,\mathrm{yr}^{-1}$ can sustain a gravitationally confined envelope. Winds from super-Eddington accretion discs are expected to reach speeds up to two orders of magnitude greater than those adopted in the crossing-time estimate. 
\citet{Kaaz_2026} proposed a complementary scenario in which some of the slow wind ({100}--\SI{400}{km s^{-1}}) falls back toward the nucleus in a fountain-like flow, while a faster component escapes along the poles. In both scenarios, the accretion phase duration may limit how long the nucleus can maintain the gas column needed to sustain the cocoon.

The duration of the LRD phase determines how long the black hole has to grow. Using the methods described by \citet{2014ApJ...784L..38M}, the mass of a black hole accreting at a constant Eddington ratio of $\lambda_{\rm Edd}=1$ and a radiative efficiency of $\epsilon=0.1$ evolves as $M_{\rm BH}(t)=M_{\rm BH,0}\exp(t/t_{\rm e})$, where $M_{\rm BH,0}$ is the initial seed mass \citep{2015ApJ...810...74A}. Following \citet{2011ApJ...728...98D}, the e-folding timescale is $t_{\rm e}=\epsilon t_{\rm E}/[(1-\epsilon)\lambda_{\rm Edd}]$. Adopting an Eddington timescale of $t_{\rm E}=\SI{383}{Myr}$ for primordial gas yields $t_{\rm e}\simeq\SI{42.6}{Myr}$ and a mass-doubling timescale of $t_{\rm e}\ln 2\simeq\SI{29.5}{Myr}$. Under these assumptions, continuous accretion for \SI{7.4}{Myr} increases the seed mass by approximately $19\%$, whereas accretion for \SI{30.8}{Myr} increases it by approximately $106\%$, slightly more than doubling the initial mass. In Eddington-limited accretion, 49--$84\%$ of the final black hole mass has been formed at the onset of a single LRD episode. A substantial fraction of the black hole's growth could have occurred outside the LRD accretion phase under the adopted assumptions. Larger growth is possible with higher radiative efficiencies and super-Eddington ratios.

However, the observable LRD phase does not necessarily encompass the entire underlying accretion phase. \citet{Matthee_2026} identified a correlation between Balmer absorption velocity and the column density of neutral hydrogen in the $n=2$ state, with the highest column densities corresponding to inflowing gas and lower column densities linked to faster outflows. Two scenarios were proposed to explain this trend: viewing-angle effects and evolutionary changes in the gas envelope. In the viewing-angle scenario, a biconical geometry is suggested, where equatorial sightlines probe high column density inflows, resulting in strong Balmer breaks. In contrast, more polar sightlines probe lower column density outflows, producing progressively bluer spectra. This agrees with 2D self-consistent modelling \citet{Sneppen_cacooon_sirrroco}, where the spherical asymmetry of the column of hydrogen atoms in the $n=2$ state gives rise to a viewing-angle dependence of the Balmer break. In the evolutionary scenario, gravity initially dominates radiation pressure in the optically thick envelope, driving inflows. As the column density decreases, radiation pressure becomes more effective at driving outflows, eventually exposing the central engine's blue spectrum as the envelope becomes optically thin. Both mechanisms could operate simultaneously, and distinguishing between them is out of scope for this work. As a consequence, the inferred duty cycle reflects not only the duration of the gas-enshrouded accretion phase but also the probability that a given sightline meets the photometric LRD selection criteria. Therefore, the underlying accretion phase may persist longer than the inferred LRD timescales, allowing for more substantial black hole growth than previously estimated.

The LRD phase may also end when gas supplied by inflows from the host galaxy or by AGN feedback no longer offsets mass loss through AGN-driven winds and accretion onto the black hole. As the gaseous envelope disperses, its covering fraction and column densities decrease, exposing the central black hole and driving the transition to a conventional AGN. \citet{Fu_et} showed that this transitional phase can exhibit strong X-ray, radio, and mid-infrared emission that is generally not observed in LRDs. Nevertheless, the remaining gas can still reprocess enough radiation to produce the rise in the rest-frame optical continuum, while electron scattering broadens the emission lines. These sources can be possible outcomes of the MIDIS LRDs. 
 
\section{Summary}\label{sec:conc}

This paper has presented a NIRCam--MIRI photometric selection for LRDs at $z>6$. This selection has been applied across JADES DR5 NIRCam images with the deepest MIRI observations to date, MIDIS and MIDIS-Red. The presented selection criterion is redshift-optimised across three overlapping redshift bins to trace the colour and compactness of LRDs. Requiring $S/N_\mathrm{MIRI}>5$ and HST non-detection yielded six visually selected LRDs at $6.3 \leq z \leq 8.5$. The photometry of the selected LRDs is fitted with three continuum models implemented in \texttt{Prospector}: a pure star-forming (SF) model, a dust obscured AGN (DOA) model, and a gas obscured AGN (GOA) model. The main conclusions are as follows.
\begin{enumerate}
    \item \textbf{NIRCam--MIRI selection recovers LRDs missed by previous selection methods.} Of the 169 MIRI-detected candidates with $S/N_\mathrm{MIRI}>5$, 48 satisfy the V-shape colour criteria in Table~\ref{tab:selection_criteria}, of which 12 are also compact in MIRI; finally, only 6 survived visual inspection and were retained as photometrically selected LRDs. As seen in Fig.~\ref{fig:final_selection}, the redshift evolution tracks built based on templates presented by \citet{2026arXiv260220247P} fall well within the selected colour cuts, implying the criteria accommodate a broad range of observed LRD continuum shapes. The template tracks suggest the selection's applicability up to $z\simeq12$. BDs can contaminate the selection, and even though the expected count in MIDIS is less than unity, they must be accounted for in wider-area surveys. 
    
    \item \textbf{A single deep MIRI pointing recovers UV luminosity functions consistent with wider-area surveys.}  The UV luminosity function at $6<z<9$ is consistent with a flat distribution over the range $-19.5\leq M_\mathrm{UV}\leq-16.5$, with $\phi(M_\mathrm{UV})\approx\SI{3.3e-5}{Mpc^{-3}mag^{-1}}$ across the three luminosity bins, as seen in Fig.~\ref{fig:UVLF}. Integrating down to $M_\mathrm{UV}=\SI{-18.5}{mag}$ yields a number density of $4.02^{+5.45}_{-2.90}\times10^{-5}\,\mathrm{Mpc}^{-3}$ in the redshift interval shown in Fig.~\ref{fig:LD_z}. These values are consistent with previous measurements from photometrically and spectroscopically selected LRD samples in wider-area surveys at similar redshifts.
    
    \item \textbf{Optical number density shows a flattening LRD number density.} The optically integrated LRD number density in Fig.~\ref{fig:opt_ld} shows little to no evolution across $6<z<10$, in contrast to the declining trend reported by several NIRCam-selected studies. This is due to MIRI's ability to extend rest-frame optical wavelength baselines, together with NIRCam, to recover LRDs with shallower slopes more effectively.
    
    \item \textbf{AGN models are favoured over pure star-forming models, with a preference for gas obscuration.} As seen from the fits in Fig.~\ref{fig:Fitting_Results_common}, two out of six LRDs fit equally well with negligible evidence for either AGN model, while three show a strong preference for the GOA model ($\Delta\mathrm{BIC}\geq 5$) and one shows weak but positive evidence ($2\leq\Delta\mathrm{BIC}<5$).
    
    \item \textbf{The GOA model yields lower black hole masses consistent with scattering-corrected virial estimates.} After bolometric correction, the black hole masses inferred from the DOA model lie near the upper end of the supermassive black hole mass range predicted by the relation of \citet{2023ApJ...957L...3P} as seen in Fig.~\ref{fig:bhmass}. Assuming that the accretion luminosity is fully reprocessed into blackbody emission and that the Eddington ratio is unity, the GOA model yields black hole masses of $\log_{10}(M_\mathrm{BH}/M_\odot)\approx 5.1$--$6.2$. These estimates are systematically 1--2 dex lower than those obtained with the DOA model and lie in the intermediate-mass regime, consistent with published virial mass estimates corrected for electron scattering. Both AGN models yield host-galaxy stellar masses of $\log_{10}(M_\star/M_\odot)\approx 7.8$--$9.6$. The black hole-to-stellar mass ratios inferred from the GOA model are closer to those observed in the local Universe \citep{2015ApJ...813...82R} than are those inferred from the DOA model.

    \item \textbf{The inferred gas cocoon radii are consistent with the radius--luminosity relation of low-redshift AGN broad-line regions.} The estimated radius from the GOA model is consistent with the characteristic scales of reverberation-mapped broad-line regions in 
    low-redshift AGN. As seen in Fig.~\ref{fig:LR}, radii range from a few to several tens of light-days. These estimated radii also agree with values obtained from modelling lower-redshift LRDs with a 2D radiative transfer model. The GOA model radii can be treated as lower limits on the cocoon radius, assuming a spherical, single-temperature emitter with effective emissivity no greater than unity.

    \item \textbf{The LRD accretion phase duration 
    exceeds the characteristic gas crossing timescale.} 
    Assuming all Lyman Break Galaxies in the $M_\mathrm{UV}$ bin provide the gas for accretion onto a black hole seed, the relative abundance of $1.9$--$7.9\%$ implies a cumulative duration of the observable LRD state of 7.4--\SI{30.8}{Myr} over the redshift interval $6<z<9$. The gas crossing timescales are 10--\SI{250}{yr}, suggesting that sustained gas replenishment is required for LRDs to maintain a gas cocoon for the entire LRD accretion phase. For a radiative efficiency of $\epsilon=0.1$ and Eddington-limited accretion, the black hole can grow by only a factor of 1.19--2.06, suggesting that a substantial fraction of its mass may have been assembled outside the observable LRD phase. However, if not all Lyman Break Galaxies undergo this phase, then the LRD accretion phase duration is a lower limit.

\end{enumerate}
These results underscore the importance of deep MIRI observations for characterising LRD demographics at high redshifts. Although the GOA model provides a physically motivated description of the observed continua, the available photometry does not uniquely discriminate between gas reprocessing and dust attenuation. MIRI observations at longer wavelengths and comparisons with independent black hole mass estimates corrected for electron scattering are needed to test the GOA model's physical interpretation further.

\begin{acknowledgements}
    This work made use of Astropy: \footnote{https://www.astropy.org} a community-developed core Python package and an ecosystem of tools and resources for astronomy \citep{astropy:2013, astropy:2018, astropy:2022}. 
    The author acknowledges useful and valuable brown dwarf discussions and data provided by Helena Kühnle. The author acknowledges Mohamed Abrash and Daniel Elgbro for discussions on statistical methods. The author acknowledges Angela Adamo for useful suggestions regarding the direction of the project. The author acknowledges Omar Irfan for providing access to Claude Fable 5.
    GSK, JM, SM, GÖ, AB acknowledge support from the Swedish National Space Agency (SNSA) under grant SNSA 2024-00216.
    
    PR acknowledges support from the University of Texas at Austin Cosmic Frontier Center.
    
    SH, ACG acknowledges support from NASA through STScI award JWST-GO-6511.
    
    PGP-G acknowledges support from grants PID2022-139567NB-I00 and PID2025-169195NB-I00 funded by Spanish Ministerio de Ciencia, Innovaci\'on y Universidades MICIU/AEI/10.13039/501100011033, and the European Union FEDER program {\it Una manera de hacer Europa}.
    
    LBF acknowledges financial support through the French Agence Nationale de la Recherche (ANR) under grant number ANR-24-CE31-7454 (CI-CNM).
    
    LC acknowledges support by grants PID2021-127718NB-100 and PID2025-169195NB-I00 from the Spanish Ministry of Science and Innovation/State Agency of Research MCIN/AEI/10.13039/501100011033 and by “ERDF A way of making Europe”.

    The Cosmic Dawn Center (DAWN) is funded by the Danish National Research Foundation under grant DNRF140. A.A. is funded/co-funded by the European Union (ERC, HEAVYMETAL, 101071865). 

    AAH acknowledges support from grant PID2025-168017NB-C22 funded by the Spanish Ministerio de Ciencia, Innovaci\'on y Universidades MICIU/ AEI/10.13039/501100011033.

    KG acknowledges funding from the University of Victoria Department of Physics and Astronomy.

    AG acknowledges support from the research project grant “Understanding the Dynamic Universe” funded by the Knut and Alice Wallenberg under Dnr KAW 2018.0067.

    AS acknowledges support from the Knut and Alice Wallenberg Foundation through the “Gravity Meets Light” project. 

    J \'A-M and MH acknowledge support by grant PID2024-158856NA-I00 from the Spanish Ministry of Science and Innovation/State Agency of Research MCIN/AEI/10.13039/501100011033 and by “ERDF A way of making Europe”.
    The authors acknowledge the use of ChatGPT (OpenAI) and Claude (Anthropic) to assist with code development, debugging, and language revision, and Grammarly to improve the grammatical accuracy, readability, and clarity of the manuscript. The authors take full responsibility for the scientific content, numerical implementation, interpretation, and conclusions presented in this work.
    Views and opinions expressed are, however, those of the authors only and do not necessarily reflect those of the European Union or the European Research Council. 
\end{acknowledgements}

\bibliographystyle{aa}
\bibliography{references}

\begin{appendix}

\onecolumn

\section{Visually Rejected Sources}
\begin{figure*}[h!p]
    \centering

    \subfigure[Cosmic ray artefact]{%
        \label{fig:rejected-cr}%
        \includegraphics[width=0.49\linewidth]{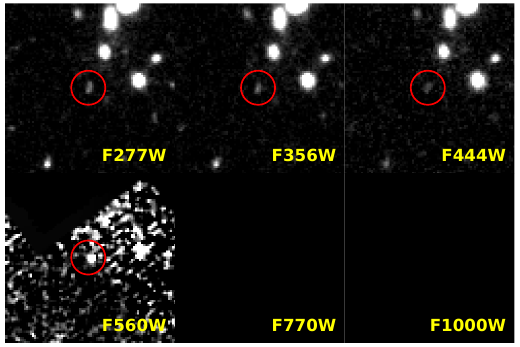}%
    }\hfill
    \subfigure[Extreme emission line galaxy]{%
        \label{fig:rejected-eel}%
        \includegraphics[width=0.49\linewidth]{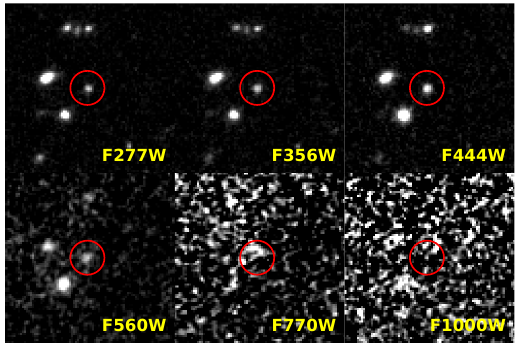}%
    }

    \subfigure[Spurious detection]{%
        \label{fig:spurious-a}%
        \includegraphics[width=0.49\linewidth]{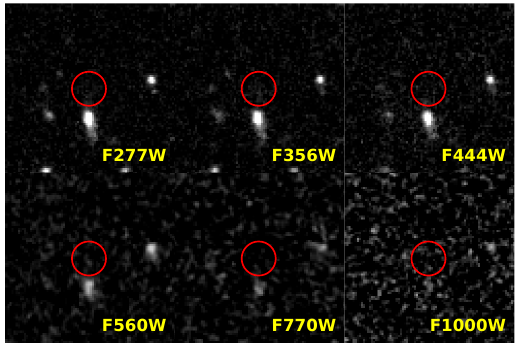}%
    }\hfill
    \subfigure[Spurious detection]{%
        \label{fig:spurious-b}%
        \includegraphics[width=0.49\linewidth]{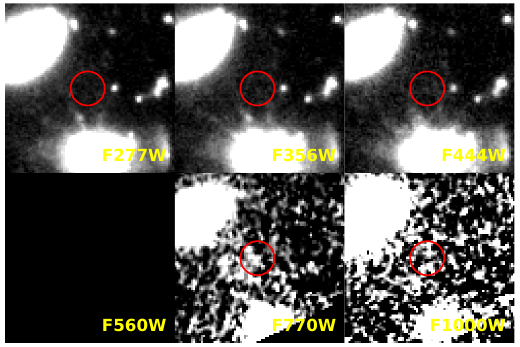}%
    }

    \subfigure[Spurious detection]{%
        \label{fig:spurious-c}%
        \includegraphics[width=0.49\linewidth]{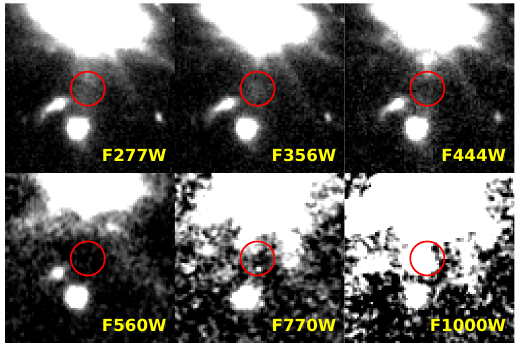}%
    }\hfill
    \subfigure[Spurious detection]{%
        \label{fig:spurious-d}%
        \includegraphics[width=0.49\linewidth]{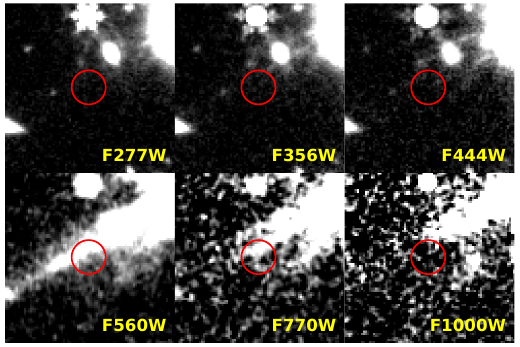}%
    }

    \caption{$\SI{5}{''}\times\SI{5}{''}$ Mosaics of the six candidates rejected during visual inspection.
    In each panel, the Long Wavelength wide-band NIRCam filter is shown at the top while the three bluest MIRI filters are presented at the bottom. Each cutout within a panel has the name of the filter in the bottom right, while a red 0.2'' radius aperture is centred around the rejected sources. If a filter has no coverage, then there will not be any aperture centred around the source.
    Panel~\subref{fig:rejected-cr} shows a cosmic ray artefact, and
    panel~\subref{fig:rejected-eel} shows an extreme emission line galaxy.
    Panels~\subref{fig:spurious-a}--\subref{fig:spurious-d} show spurious detections.}
    \label{fig:rejected-mosaics}
\end{figure*}

Sources which are rejected in visual selection after the colour-compactness selection presented in Sect.~\ref{sec:selection} are presented in Fig.~\ref{fig:rejected-mosaics}.
\label{sec:rejected_sources_from_visual}
\twocolumn
\section{Aperture corrections}
Aperture corrections presented in Table~\ref{tab:jwst_aperture_corrections} were used for aperture photometry done on non-PSF-matched images of radius \SI{0.2}{\arcsecond} in Sect.~\ref{sec:photometry}.
\label{sec:aperture_corrections}
\begin{table}[H]
    \caption{Aperture correction factor for the JWST
    NIRCam and MIRI filters used for \SI{0.2}{\arcsecond} radius aperture photometry. }
    \label{tab:jwst_aperture_corrections}
    \centering
    \begin{tabular}{cc}
        \hline\hline
        Filter & Correction \\
        \hline
        \multicolumn{2}{c}{{NIRCam}} \\
        F070W & 1.3108 \\
        F090W & 1.2973 \\
        F115W & 1.2591 \\
        F140M & 1.2505 \\
        F150W & 1.2496 \\
        F182M & 1.2246 \\
        F200W & 1.2159 \\
        F210M & 1.2076 \\
        F250M & 1.1907 \\
        F277W & 1.2327 \\
        F300M & 1.2681 \\
        F335M & 1.3464 \\
        F356W & 1.3749 \\
        F360M & 1.3891 \\
        F410M & 1.4314 \\
        F430M & 1.4398 \\
        F444W & 1.4393 \\
        F460M & 1.4426 \\
        F480M & 1.4416 \\
        \hline
        \multicolumn{2}{c}{{MIRI}} \\
        F560W  & 2.0470 \\
        F770W  & 2.2231 \\
        F1000W & 2.5709 \\
        \hline
    \end{tabular}
\end{table}

\section{Derivation of the effective blackbody radius}
\label{app:blackbody_radius}
The GOA model continuum associated with the gas surrounding the AGN can be approximated using a blackbody-like spherical photosphere of radius $R_{\mathrm{BB}}$, with a uniform rest-frame temperature $T_{\mathrm{BB}}$. The emission radiating from the cocoon is required to be isotropic and described with a Planck function outward at each surface element to derive the radius of the blackbody. For an emergent intensity that is a Planck function, the outward spectral energy flux per unit photospheric area is given as 
\begin{align}
F_{\mathrm{surf}}(\nu)
  &= \int_{\mathrm{out}} I_\nu \cos\theta\,\mathrm{d}\Omega \notag \\
  &= 2\pi B_\nu(T_{\mathrm{BB}})
     \int_0^{\pi/2} \cos\theta \sin\theta\,\mathrm{d}\theta \notag \\
  &= \pi B_\nu(T_{\mathrm{BB}}). \label{eq:bb_surface_flux}
\intertext{The bolometric luminosity emitted by the blackbody is the flux emitted per surface element multiplied by the emitting area. Starting with integrating the flux over the rest-frame frequency $\nu$}
L_{\mathrm{BB}}
\equiv\int_0^\infty L_{\mathrm{BB}}(\nu)\,\mathrm d\nu &=\int_0^\infty 4\pi R_{\mathrm{BB}}^2 F_{\mathrm{surf}}(\nu) \mathrm{d}\nu, \notag 
\intertext{then integrating after substituting Eq.~\eqref{eq:bb_surface_flux} and the functional form of $B_\nu(T_{\mathrm{BB}})$ gives}
 \int_0^\infty L_{\mathrm{BB}}(\nu)\,\mathrm d\nu
&= 4\pi R_{\mathrm{BB}}^2
   \frac{2\pi k_{\mathrm B}^4}{h^3c^2} T_{\mathrm{BB}}^4
   \frac{\pi^4}{15}. \notag
\intertext{The Stefan-Boltzmann constant is $\sigma_{\mathrm{SB}}=2\pi^5 k_{\mathrm B}^4/(15h^3c^2)$. The total luminosity emitted by a blackbody is given by the integral over the frequencies}
L_{\mathrm{BB}}
\equiv \int_0^\infty L_{\mathrm{BB}}(\nu)\,\mathrm d\nu&= 4\pi R_{\mathrm{BB}}^2\sigma_{\mathrm{SB}}T_{\mathrm{BB}}^4 .\notag
\intertext{Rearranging to get the radius of the blackbody}
R_{\mathrm{BB}}
&=
\left[
\frac{L_{\mathrm{BB}}}
{4\pi\sigma_{\mathrm{SB}}T_{\mathrm{BB}}^4}
\right]^{1/2}.\label{final}
\end{align}

At redshift $z$, the observed frequency is $\nu_{\mathrm{obs}}=\nu/(1+z)$. The observed-frame flux density of the blackbody is 
\begin{align}
    f_{\mathrm{BB}}^{\mathrm{obs}}(\nu_{\mathrm{obs}})&= \frac{1+z}{4\pi D_L^2}L_{\mathrm{BB}}(\nu),\label{eq:fbb} 
\intertext{where $D_L$ is the luminosity distance and $1+z$ factor comes from converting from emitted to observed frame \citep{Hogg:1999ad}. A rest-frame normalisation wavelength $\lambda_0=\SI{5500}{\angstrom}$, corresponding to rest-frame normalisation frequency $\nu_0=c/\lambda_0$, corresponds to observed frequency of $\nu_{\mathrm{obs},0}=\nu_0/(1+z)$. Then the observed flux at the normalisation frequency of the GOA continuum with respect to variables fitted in Sect.~\ref{sec:models} and Table~\ref{tab:my-table} is}
    f_{\mathrm{\nu_{0},BB}}\equiv f_{\mathrm{BB}}^{\mathrm{obs}}(\nu_{\mathrm{obs},0})&=f_\mathrm{BB} f_{\nu_0,\star},\notag
\intertext{where $f_\mathrm{BB}$ is the blackbody-to-stellar-flux-density ratio and $f_{\nu_0,\star}$ is stellar flux density at $\nu_0$. Since all the radiation comes from a radius $R_\mathrm{BB}$ regardless of frequency, then using Eqs.~\eqref{final} and \eqref{eq:fbb} and the expression above}
R_{\mathrm{BB}}
  &= D_L \left[
     \frac{f_{\mathrm{\nu_{0},BB}}}
          {\pi(1+z) B_{\nu_0}(T_{\mathrm{BB}})}
     \right]^{1/2}.     
\end{align}

\onecolumn

\section{LRD flux measurements}
\label{app:midis_selection_photometry}
Table~\ref{tab:midis_selection_photometry} presents the aperture photometry of JADES and MIDIS/MIDIS-Red images of the six LRDs. The top section of the table lists the total, aperture-corrected flux densities (in nJy) for 14 NIRCam filters (F090W--F480M) spanning both medium and wide bands and three MIRI filters (F560W, F770W, F1000W). The measurements are obtained using \SI{0.2}{\arcsecond} radius apertures on non-PSF-matched images, with their uncertainties derived from drizzling-scaled variance maps (Sect.~\ref{sec:photometry}). The corresponding aperture corrections are presented in Table~\ref{tab:jwst_aperture_corrections} in Appendix~\ref{sec:aperture_corrections}. Archival HST photometry is omitted as all sources are HST dropouts ($\mathrm{SNR}_{\mathrm{HST}}<3$).

The bottom section of Table~\ref{tab:midis_selection_photometry} reports the compactness ($C_i$) defined by Eq.~\eqref{compactness_equation} as the ratio of the flux $f_\nu$ in the $\SI{0.5}{\arcsecond}$ and $\SI{0.2}{\arcsecond}$ radius apertures, for each source in the three MIRI filters (F560W, F770W, F1000W). The compactness is only measured for a source detected with $\mathrm{SNR}_{\mathrm{MIRI}} >5$. Lower compactness values indicate more concentrated emission. The compactness selection criteria are listed in Table~\ref{tab:selection_criteria}. 

\begin{table*}[h!]
\caption{JWST NIRCam and MIRI flux densities, and MIRI compactness measurements for the six selected MIDIS LRDs. The top section lists the aperture-corrected flux densities (in nJy) for a \SI{0.2}{''} radius aperture 
across the NIRCam filters (F090W -- F480M) and three MIRI filters (F560W, F770W, F1000W), with their corresponding uncertainties. The bottom section lists the MIRI compactness defined by Eq.~\eqref{compactness_equation} for the three MIRI filters. Double dashes (-{}-) indicate no filter coverage or no measurement for that source.} 
\label{tab:midis_selection_photometry}
\centering
\small
\renewcommand{\arraystretch}{1.27}
\setlength{\tabcolsep}{1.5pt}
\begin{tabular*}{\textwidth}{@{\extracolsep{\fill}}lcccccc@{}}
\hline\hline
Filter & JADES116720 & JADES121003 & JADES124327 & JADES126594 & JADES210600 & JADES211388 \\
\hline
\noalign{\smallskip}
\multicolumn{7}{@{}l}{\bfseries Flux density (nJy)} \\
NIRCam/F090W & -{}- & -{}- & -{}- & -{}- & $21.1\,\mathord{\pm}\,1.1$ & $0.41\,\mathord{\pm}\,0.76$ \\
NIRCam/F115W & $1.57\,\mathord{\pm}\,0.55$ & $5.01\,\mathord{\pm}\,0.93$ & $3.13\,\mathord{\pm}\,0.78$ & $4.32\,\mathord{\pm}\,0.90$ & $28.69\,\mathord{\pm}\,0.82$ & $7.78\,\mathord{\pm}\,0.57$ \\
NIRCam/F150W & $3.47\,\mathord{\pm}\,0.60$ & $5.6\,\mathord{\pm}\,1.0$ & $3.14\,\mathord{\pm}\,0.85$ & $9.79\,\mathord{\pm}\,1.00$ & $27.77\,\mathord{\pm}\,0.89$ & $20.21\,\mathord{\pm}\,0.62$ \\
NIRCam/F182M & $7.7\,\mathord{\pm}\,3.2$ & $1.6\,\mathord{\pm}\,3.6$ & $1.3\,\mathord{\pm}\,1.2$ & $10.9\,\mathord{\pm}\,1.1$ & $26.6\,\mathord{\pm}\,1.2$ & $19.9\,\mathord{\pm}\,4.1$ \\
NIRCam/F200W & $3.69\,\mathord{\pm}\,0.57$ & $6.29\,\mathord{\pm}\,0.88$ & $3.33\,\mathord{\pm}\,0.76$ & $8.54\,\mathord{\pm}\,0.98$ & $27.39\,\mathord{\pm}\,0.73$ & $20.53\,\mathord{\pm}\,0.59$ \\
NIRCam/F210M & $2.3\,\mathord{\pm}\,4.1$ & -{}- & $3.2\,\mathord{\pm}\,1.4$ & $9.6\,\mathord{\pm}\,1.3$ & $29.5\,\mathord{\pm}\,1.4$ & $27.5\,\mathord{\pm}\,5.1$ \\
NIRCam/F277W & $3.11\,\mathord{\pm}\,0.18$ & $5.25\,\mathord{\pm}\,0.29$ & $3.54\,\mathord{\pm}\,0.29$ & $10.78\,\mathord{\pm}\,0.28$ & $36.63\,\mathord{\pm}\,0.28$ & $22.19\,\mathord{\pm}\,0.21$ \\
NIRCam/F335M & $3.50\,\mathord{\pm}\,0.33$ & $5.24\,\mathord{\pm}\,0.51$ & $7.33\,\mathord{\pm}\,0.52$ & $17.33\,\mathord{\pm}\,0.49$ & $40.41\,\mathord{\pm}\,0.53$ & $25.98\,\mathord{\pm}\,0.37$ \\
NIRCam/F356W & $5.55\,\mathord{\pm}\,0.23$ & $6.94\,\mathord{\pm}\,0.34$ & $8.64\,\mathord{\pm}\,0.34$ & $15.04\,\mathord{\pm}\,0.34$ & $110.45\,\mathord{\pm}\,0.38$ & $29.60\,\mathord{\pm}\,0.25$ \\
NIRCam/F410M & $9.57\,\mathord{\pm}\,0.54$ & $11.63\,\mathord{\pm}\,0.49$ & $16.46\,\mathord{\pm}\,0.49$ & $21.84\,\mathord{\pm}\,0.86$ & $58.54\,\mathord{\pm}\,0.50$ & $35.98\,\mathord{\pm}\,0.33$ \\
NIRCam/F430M & -{}- & -{}- & $19.5\,\mathord{\pm}\,1.5$ & $31.8\,\mathord{\pm}\,1.6$ & $63.0\,\mathord{\pm}\,1.6$ & -{}- \\
NIRCam/F444W & $17.86\,\mathord{\pm}\,0.32$ & $21.33\,\mathord{\pm}\,0.48$ & $19.43\,\mathord{\pm}\,0.49$ & $40.61\,\mathord{\pm}\,0.48$ & $115.17\,\mathord{\pm}\,0.49$ & $74.01\,\mathord{\pm}\,0.35$ \\
NIRCam/F460M & -{}- & -{}- & $19.5\,\mathord{\pm}\,2.1$ & $19.8\,\mathord{\pm}\,2.1$ & $77.3\,\mathord{\pm}\,2.1$ & -{}- \\
NIRCam/F480M & -{}- & -{}- & $24.0\,\mathord{\pm}\,1.6$ & $27.9\,\mathord{\pm}\,1.6$ & $285.3\,\mathord{\pm}\,1.7$ & -{}- \\
\noalign{\smallskip}
MIRI/F560W & -{}- & $37.5\,\mathord{\pm}\,6.3$ & $46.3\,\mathord{\pm}\,2.3$ & -{}- & $114.3\,\mathord{\pm}\,2.3$ & $109.4\,\mathord{\pm}\,5.8$ \\
MIRI/F770W & $49.2\,\mathord{\pm}\,4.7$ & $69\,\mathord{\pm}\,13$ & $36.3\,\mathord{\pm}\,4.9$ & $99.5\,\mathord{\pm}\,6.4$ & $176.0\,\mathord{\pm}\,3.9$ & -{}- \\
MIRI/F1000W & $84\,\mathord{\pm}\,11$ & $126\,\mathord{\pm}\,59$ & $46\,\mathord{\pm}\,11$ & $150\,\mathord{\pm}\,13$ & $187.1\,\mathord{\pm}\,7.9$ & -{}- \\
\noalign{\smallskip}\hline\noalign{\smallskip}
\multicolumn{7}{@{}l}{\bfseries Compactness} \\
MIRI/F560W & -{}- & $2.19\,\mathord{\pm}\,0.55$ & $1.61\,\mathord{\pm}\,0.14$ & -{}- & $1.62\,\mathord{\pm}\,0.06$ & $1.78\,\mathord{\pm}\,0.16$ \\
MIRI/F770W & $1.65\,\mathord{\pm}\,0.29$ & $1.30\,\mathord{\pm}\,0.53$ & $1.80\,\mathord{\pm}\,0.41$ & $1.61\,\mathord{\pm}\,0.19$ & $1.62\,\mathord{\pm}\,0.07$ & -{}- \\
MIRI/F1000W & $1.98\,\mathord{\pm}\,0.42$ & -{}- & $1.32\,\mathord{\pm}\,0.69$ & $1.98\,\mathord{\pm}\,0.27$ & $1.81\,\mathord{\pm}\,0.13$ & -{}- \\
\hline
\end{tabular*}

\end{table*}

\end{appendix}
\end{document}